\documentclass[fleqn,usenatbib]{mnras}

\usepackage{newtxtext,newtxmath}
\usepackage{hyperref}
\usepackage{multirow}

\usepackage[T1]{fontenc}
\DeclareUnicodeCharacter{2212}{-}

\DeclareRobustCommand{\VAN}[3]{#2}
\let\VANthebibliography\thebibliography
\def\thebibliography{\DeclareRobustCommand{\VAN}[3]{##3}\VANthebibliography}

\usepackage{graphicx}	
\usepackage{amsmath}	
\usepackage[nolist]{acronym}
\usepackage{tablefootnote}
\usepackage{array}
\usepackage{multirow,multicol}
\usepackage{comment}
\usepackage{xspace}

\newcommand{\ltsima}{$\buildrel < \over \sim$}
\newcommand{\lsim}{\lower.5ex\hbox{\ltsima}}
\newcommand{\gtsima}{$\buildrel > \over \sim$}
\newcommand{\gsim}{\lower.5ex\hbox{\gtsima}}

\newcommand{\swift}{{\it Swift}\xspace}
\newcommand{\xmm}{{\it XMM-Newton}\xspace}
\newcommand{\EP}{{\it EP}\xspace}
\newcommand{\EPFXT}{{{\it EP}-FXT}\xspace}
\newcommand{\fullEP}{{\it Einstein Probe}\xspace}
\newcommand{\nustar}{{\it NuSTAR}\xspace}

\newcommand{\src}{\mbox{SXP 523}\xspace}

\title[Cao et al.]{Broadband X-ray Analyses of SXP 523 Observed by the Einstein Probe and NuSTAR during Outburst and its Pronounced Cyclic Optical Flares}

\author[]{Zheng Cao$^{1}$,
Yanjun Xu$^{1,2}$\thanks{E-mail: xuyj@ihep.ac.cn},
Frank Haberl$^{3}$,
Wenda Zhang$^{4}$,
Kangting Wang$^{1}$
\\
$^{1}$ State Key Laboratory of Particle Astrophysics, Institute of High Energy Physics, Chinese Academy of Sciences, Beijing 100049, People’s Republic of China \\
$^{2}$ School of Astronomy and Space Sciences, University of Chinese Academy of Sciences, Beijing 100049, People’s Republic of China \\
$^{3}$ Max-Planck-Institut für extraterrestrische Physik, Gießenbachstraße 1, 85748 Garching, Germany \\
$^{4}$ National Astronomical Observatories, Chinese Academy of Sciences, Beijing 100101, People’s Republic of China 
} 

\date{}

\pubyear{2026}
\begin{document}
\label{firstpage}
\pagerange{\pageref{firstpage}--\pageref{lastpage}}
\maketitle 


\begin{abstract}
We present findings derived from the broadband X-ray observations of the high-mass X-ray binary pulsar SXP 523 in the Small Magellanic Cloud (SMC) observed by the \fullEP and \nustar, during its recent Type I outburst in 2024. Through broadband X-ray spectral modelling of \src, we measure the cut--off energy in the high energy band of \src yielding $E_{\rm cut}=7.9^{+1.4}_{-0.9}$~keV, a value positioned at the low end of the distribution of high cut--off energies in Be/X-ray pulsars, arsing from its relatively low accretion rate at the time of the Type I outburst. Based on the X-ray periodicity analysis of the \nustar data, we obtain a refined and updated pulsation period measurement of \src, $P_{\rm spin}=511.39\pm0.03$ s, when compared with prior measurements, revealing a long-term spin-up evolution with the average spin-up rate estimated to be ${\dot{P}} = (-2.49 \pm 0.03) \times 10^{-3} \text{ s day}^{-1}$. \src exhibits a simple-peak pulse profile across the \nustar band, suggesting accretion occurring in the sub-critical regime. A tentative dip ($\sim1.6\sigma$) emerges around 16 keV in the pulsed fraction as a function of energy. Assuming the feature is intrinsic to \src and originates from Cyclotron resonant scattering, we obtain an estimate of the magnetic field strength of \src as $\sim$$1.8\times10^{12}$~G. The optical light curve of \src observed by the OGLE-IV project, is marked by pronounced cyclic modulations with an exceptional amplitude ($\sim$90\% flux increase). We find a periodicity of 850$\pm$15 days in the optical light curve, which could be orbital or super--orbital in nature. If it is correlated with the orbital period, SXP 523 stands out possessing one of the longest orbital periods among Be/X-ray pulsars.

\end{abstract}




\section{Introduction}
\label{sec:intro}
The Small Magellanic Cloud (SMC), as one of the nearest metal--poor dwarf galaxies undergoing active star formation, serves as a uniquely powerful laboratory for the study of high-mass X-ray binaries (HMXBs), and is also a backyard laboratory for studying stellar evolution and their remnants in the early cosmos. Due to its proximity, favourable viewing angle, and low foreground absorption, the SMC is known to host an exceptionally large population of these systems, with nearly 150 confirmed and candidate HMXBs. The vast majority of the HMXBs in the SMC contain neutron stars accreting material from Be-type companions \citep{Haberl2016, Antoniou2019}, and only one confirmed Supergiant X-ray Binary (sgXRB) has been identified so far, SMC X-1 \citep{web72}. Currently confirmed Be/X-ray Binaries (BeXRBs) in the Milky Way and Magellanic Clouds comprise neutron stars and white dwarfs \citep[e.g.,][]{stu12,coe20,mar25} fed by rotating Be stars with circumstellar decretion discs. The nature regarding the only black hole BeXRB candidate, MWC 656, is still debated (\citealt{cas14,jan23}; and see \citealt{reig26} for a recent review of BeXRBs). The number of BeXRBs found in the SMC so far outnumber their Galactic counterparts \citep{rag05,for23}, forming a unique and homogeneous sample for population studies at known distance. Thus the chances of finding BeXRBs in the SMC are exceedingly high considering that its mass is only about one percent of that of the our own galaxy. Also the ratio of BeXRBs to sgXRBs in the SMC is about an order of magnitude higher than that in the Milky Way \citep{hab00}, which is attributed to the low metallicity galactic environment in the SMC at about one quarter solar metallicity, and the recent bursts of star formation occurring $\sim$25--60 Myr ago \citep{anto10,anto16}. Theoretical calculations demonstrate that low metallicity could reduce the strength of stellar winds from massive stars \citep{vink01}, and also enhance the X-ray radiation output efficiency in BeXRBs \citep{liu24}, which help explain the outstandingly large fraction of BeXRBs detected in the SMC. Among the known BeXRBs in the SMC, the sources with detected pulsation have been systematically catalogued, providing critical insights into the accretion physics, magnetic field evolution, and binary dynamics of neutron stars across a wide range of spin periods \citep[e.g.,][]{klus14,yang17}. It is within this context that SXP~523 has emerged as an object of considerable interest, distinguished by its long spin period, which is an ideal target for the study of slowly rotating accretion powered neutron star systems.

\src is a transient X-ray binary pulsar with a Be star companion in the SMC, first discovered during its outburst by \swift \citep{stu11}. Its X-ray pulsation was subsequently detected by the {\it Suzaku} satellite with a neutron star spin period of 522.3$\pm$0.1 s in 2012 \citep{wada12,wad13}. The spin periods in BeXRBs are known to display a bimodal distribution, peaking at $\sim$10s and $\sim$200s, respectively, proposed to be produced by two types of supernovae \citep{kni11} or different accretion modes \citep{cheng14,xu19}. \src is among the slowest rotating BeXRBs, with a spin period that places it at the high end of the known spin period distribution for accreting SMC pulsars. The long spin period of \src is interesting in the context of the empirical correlation between spin period and orbital properties in BeXRBs, where longer spin periods are typically believed to be associated with wider orbits, higher eccentricity and lower mass-transfer rates \citep{Corbet1986, Okazaki2001}. However, a small number of BeXRBs with wide orbits and very low eccentricity have also been unexpectedly found, which is believed to be formed under certain special initial conditions and thus receive minimal kicks \citep[see the discussions in e.g.,][]{pf02,reig11}. \src therefore offers a relatively rare opportunity to probe the regime of slow accretion-powered pulsars, potentially representing a neutron star in a wide orbit with the eccentricity and accretion modes configured by its a priori conditions at formation and subsequent evolutionary progress.

Despite its identification as a BeXRB pulsar over a decade ago, a more comprehensive characterization of \src has remained elusive. Prior to the {\it Suzaku} observation during its outburst in 2012, several archival \textit{XMM-Newton} observations have been reported to have caught \src serendipitously at low flux states \citep{stu11,wad13}. However, these observations were limited in both energy coverage and temporal baseline, precluding a detailed investigation of the physical mechanisms governing accretion onto this exceptional system. In particular, the broadband X-ray spectrum, essential for constraining the emission processes, the geometry of the accretion column, and the magnetic field strength via cyclotron resonance scattering features, has never been studied across the bandpass afforded by contemporary observatories. Likewise, the long-term evolution of the spin period and the underlying accretion torque history remain elusive. The physical characteristics of the companion star and the orbital properties of BeXRB systems are usually revealed via observations in the optical and near-infrared bands \citep[e.g., see the references in][]{reig26}. Therefore, a comprehensive multi-wavelength study of the long-term flux variability of \src is of equal importance, as it holds the key to constrain the dynamical coupling between the neutron star magnetosphere and the circumstellar disc of the Be star, as well as the underlying mass-transfer processes in such systems.

\section{X-ray observations and data analysis}
\label{sec:reduction}

\subsection{Einstein Probe}

A new outburst of \src was discovered by \textit{Einstein Probe} (\textit{EP}) during a regular monitoring program of the SMC using the onboard Follow--up X--ray Telescope (FXT) on 2024 August 15th. \EPFXT observed \src with multiple snapshots from 2024 July 15th to October 22nd, then further observations of the corresponding SMC regions were prohibited due to solar constraints. The outburst had ended when \EPFXT resumed monitoring of the region of \src\ on 2025 May 18th. Following the discovery of the outburst, we requested an additional ToO observation of \EPFXT with longer exposure coordinated with \nustar to obtain a broadband X-ray coverage on 2024 October 27th, when the source appeared to rise in flux compared to the initial \EPFXT detection (see Table \ref{tab:monitor} for details).

We reduced all the \EPFXT observations following standard procedures using the FXT Data Analysis Software (\texttt{FXTDAS}) v1.20 with CALDB v1.21.  \EPFXT consists of two identical and co-aligned telescope units, FXTA and FXTB, both observed \src in the full-frame (FF) mode with thin filters. The source spectra were extracted using a circular region with a radius of 50\arcsec\ centered on the source position from FXTA and FXTB, respectively. Corresponding background spectra were selected from source-free areas with a radius of 300\arcsec\ within the field-of-view. The spectra extracted from the \EPFXT monitoring data were rebinned to have a minimum count of one per bin.

\begin{table*}
\centering
\caption[]{\EPFXT monitoring observations of \src with the best-fit spectral parameters. Both FXTA and FXTB data were taken in the FF mode, pile-up effects were negligible at such flux levels \citep{zhang25}. The best-fit spectral parameters of $N_{\rm H}^{\rm SMC}$ and $\Gamma$ are obtained from joint fits of FXTA and FXTB, and the quoted X-ray flux in 0.2--10 keV is the average value from the two modules. An asterisk (*) denotes a parameter that is fixed during the spectral fitting.}
\label{tab:monitor}
\begin{tabular}{c|ccc|ccccc}
\hline\hline\noalign{\smallskip}
\multicolumn{1}{l|}{No.} &
\multicolumn{1}{c}{ObsID} &
\multicolumn{1}{c}{Observation time} &
\multicolumn{1}{c|}{Exposure} &
\multicolumn{1}{c}{$N_{\rm H}^{\rm SMC}$} &
\multicolumn{1}{c}{$\Gamma$} &
\multicolumn{1}{c}{$F_{\rm 0.2-10\,keV}$} &
\multicolumn{1}{c}{Cstat/dof} \\
&  & 
\multicolumn{1}{c}{(UT)} &
\multicolumn{1}{c|}{(s)}  &
\multicolumn{1}{c}{(10$^{21}$ cm$^{-2}$)}  &    &
\multicolumn{1}{c}{(10$^{-13}$~erg~cm$^{-2}$~s$^{-1}$)}   & \\
\noalign{\smallskip}\hline\noalign{\smallskip}
1  &11908428033    &2024-07-15T00:58:20      &783        &1*     &<0.9   & $31^{+6}_{-29}$   &7.7/16      \\
2  &11908428035    &2024-08-01T21:45:35      &715        &...     &...   & <$15$   &...      \\
3  &11908428055    &2024-08-15T03:30:30      &2296       & <7.2             & 0.8$^{+0.5}_{-0.3}$   & $11^{+7}_{-5}$       & 75.4/71     \\
4  &11908604681    &2024-09-12T17:46:03      &552        &...     &...   &< $4.5$     &...      \\
5  &11908655361    &2024-09-26T18:10:29      &1296       &<9.2     &<1.5   & $9^{+16}_{-6}$    &28.4/25      \\
6  &11908756227    &2024-10-22T19:25:50      &1166       & <3.6       &  0.9$^{+0.3}_{-0.2}$     & $(43^{+19}_{-14}$    &  114.7/135      \\ 
7  &11900232320    &2025-05-18T14:17:32      &1365       &...     &...   &< $1.3$     &...      \\
8  &11900248832    &2025-05-28T09:24:43      &937        &...     &...   &< $2.6$      &...      \\
9  &11900264320    &2025-06-09T04:58:40      &1775       &...     &...   &<$1.6$      &...      \\
10  &11900276096   &2025-06-18T19:32:02      &1443       &...     &...   &<$3.3$     &...      \\
11  &11900379648   &2025-09-04T21:47:44      &1248       &...    &...   &<$1.2$      &...      \\
12  &11900398720   &2025-09-17T02:54:31      &1351       &...    &...   &<$0.64$     &...      \\
13  &11900414464   &2025-09-28T18:20:35      &1172       &...    &...   &<$2.7$     &...      \\
14  &11900429568   &2025-10-10T18:04:42      &1219       &...    &...   &<$2.0$     &...      \\

\noalign{\smallskip}\hline
\end{tabular}
\end{table*}

\subsection{NuSTAR}

\begin{table*}
\centering
\caption[]{Joint \EP and \nustar observations of \src\ with the best-fit broadband X-ray modelling parameters. The X-ray flux in the 0.2--10 keV and 10--30 keV bands are average values measured by FPMA and FPMB.}
\label{tab:jointobs}
\begin{tabular}{lccc|cccccc}
\hline\hline\noalign{\smallskip}
\multicolumn{1}{l}{Instrument} &
\multicolumn{1}{c}{ObsID} &
\multicolumn{1}{c}{Start Time} &
\multicolumn{1}{c}{Exposure} &
\multicolumn{1}{|c}{$N_{\rm H}^{\rm SMC}$} &
\multicolumn{1}{c}{$\Gamma$} &
\multicolumn{1}{c}{$E_{\rm cut}$} &
\multicolumn{1}{c}{$F_{\rm 0.2-10~keV}$} &
\multicolumn{1}{c}{$F_{\rm 10-30~keV}$} & 
\multicolumn{1}{c}{$\chi^2/\nu$} \\
\multicolumn{1}{l}{} &
\multicolumn{1}{c}{} &
\multicolumn{1}{c}{(UT)} &
\multicolumn{1}{c}{(ks)} &
\multicolumn{1}{|c}{(10$^{21}$ cm$^{-2}$)} &
\multicolumn{1}{c}{} &
\multicolumn{1}{c}{(keV)} &
\multicolumn{1}{c}{(erg cm$^{-2}$ s$^{-1}$)} &
\multicolumn{1}{c}{(erg cm$^{-2}$ s$^{-1}$)} & \\
\noalign{\smallskip}\hline\noalign{\smallskip}
\EPFXT  & 08500000171  &2024-10-27T19:39:40 & 5.02 &  \multirow{2}{*}{<3.5} &\multirow{2}{*}{0.4$^{+0.2}_{-0.1}$} & \multirow{2}{*}{7.9$^{+1.4}_{-0.9}$} &\multirow{2}{*}{($2.4\pm0.3$)$\times10^{-12}$} &\multirow{2}{*}{($2.1\pm0.3$)$\times10^{-12}$}  &\multirow{2}{*}{267.5/270} \\
\nustar  & 91001352002  & 2024-10-27T18:46:09  & 36.6 &  \\
\hline
\end{tabular}
\end{table*}

\nustar observed \src on 2024 October 27 starting from UT 2024-10-27T18:46:09 (ObsID: 91001352002). We reduced the \nustar observation of \src following standard procedure using NuSTAR-DAS pipeline v.2.1.4 and CALDB v20260223 with updated Clock Correction file. The resulting exposure times are 48.6 ks and 48.4 ks for FPMA and FPMB, respectively. The source spectra were extracted from a circular region with the radius of 80\arcsec\ from the two \nustar focal plane modules (FPMA and FPMB). Corresponding background spectra were extracted from circular regions with the radius of 100\arcsec\ from source-free areas in the detectors and avoiding stray-light regions. For timing analysis, we applied barycenter corrections to the event files, transferring the photon arrival times to the barycenter of the solar system using JPL Planetary Ephemeris DE-200, and extracted source light curves from the same region as the energy spectra with a 0.01s time bin.

\section{Results}
\subsection{Joint EP and NuSTAR Spectral Analysis}
\label{sec:spec}

\begin{figure}
    \centering
    \includegraphics[width=0.48\textwidth]{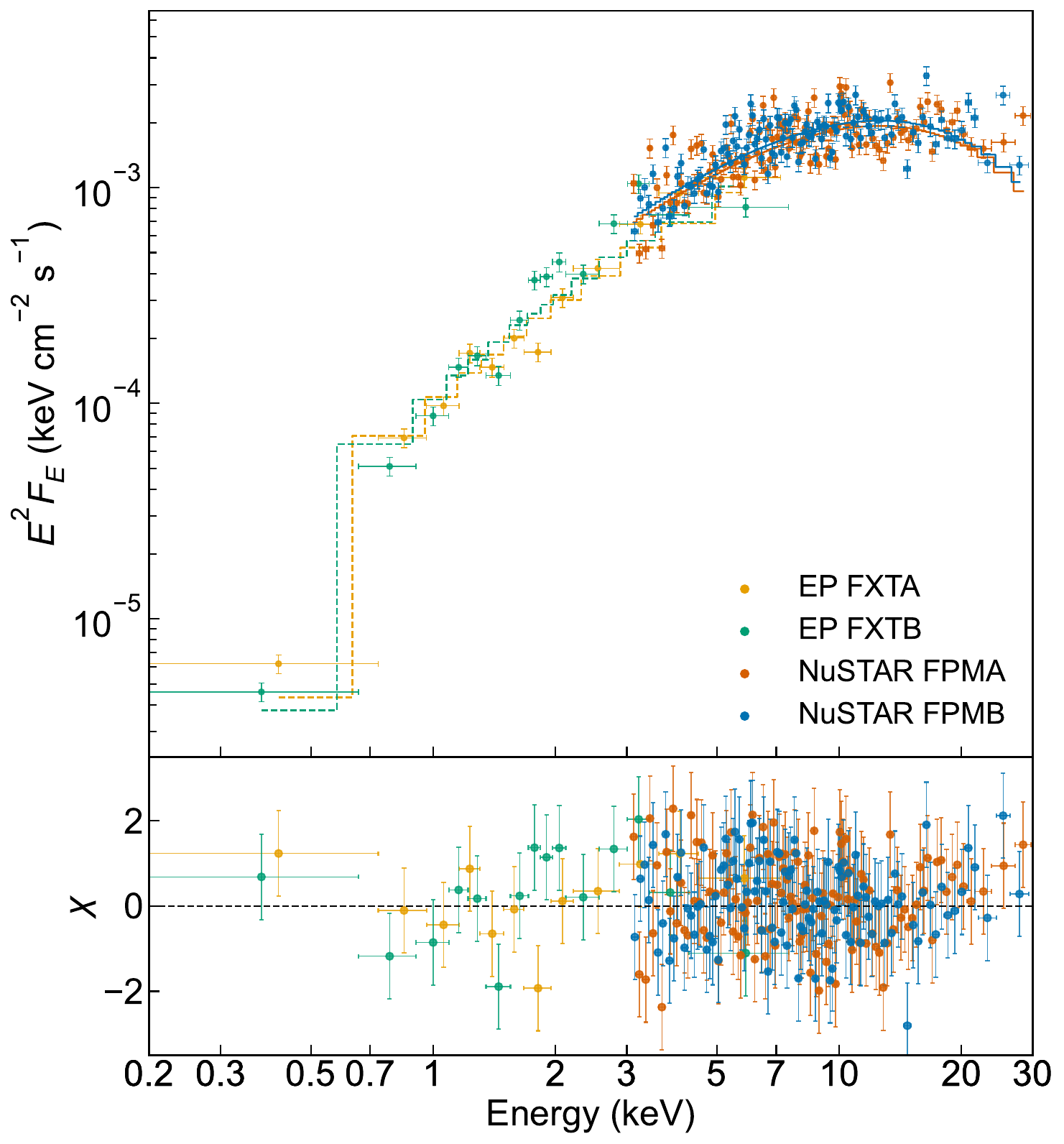}
    \caption{Broadband X-ray spectrum of SXP 523 folded with the best-fit model. 
            X-ray spectrum in 0.2 ---30 keV (\textit{upper panel}):
            \EPFXT data are shown in yellow and green, 
            \nustar spectra in orange and blue, and
            the best-fit model is plotted in dashed lines.
         Fit residuals represented in units of $\chi$ (\textit{bottom panel}).
            }
    \label{fig:sxp523_spectrum}
\end{figure}

 In this work, we perform all spectral modeling in XSPEC v12.14.1 \citep{xspec}. All uncertainties of the best-fit spectral parameters are reported at the 90\% confidence level unless otherwise clarified. 
 
 To enable $\chi^2$ statistics for the joint \EP and \nustar spectral analysis, we group the joint \EPFXT and  \nustar spectra to have the minimum counts of 20 per energy bin. We fit the \nustar\ spectra in the 3.0--30 keV band (the \nustar spectra of \src become background dominated above 30 keV), the \EPFXT spectrum in the 0.2--10.0 keV band and ignore bad channels. Cross-normalization constants are allowed to vary freely for \nustar FPMA, FPMB and \EP-FXTB, and assumed to be unity for \EP-FXTA. The best-fit values are within 30\% of unity with about 20\% of statistical errors, with the flux measured by \nustar being slightly higher.

For the absorption along the line of sight we used two components, one accounting for the foreground absorption in the Galaxy with abundances in the interstellar medium (ISM) following \citet{2000ApJ...542..914W} and atomic cross-sections from \citet{1996ApJ...465..487V}. The Galactic column density, $N_{\rm H}^{\rm Gal}$, was taken from \citet{dickey1990hi} and fixed in the fit at 
5.5$\times10^{20}$~cm$^{-2}$. For the absorption local to the source and in the ISM of the SMC, we assumed elemental abundances of 1.0 for He and 0.2 solar for elements with $Z>2$ \citep{1992ApJ...384..508R} and left the column density free in the fit.

The broadband X-ray spectra of \src\ can be well described by an absorbed cut--off power--law model: {\tt TBabs*TBvarabs*cutoffpl} (in XSPEC syntax), with the reduced Chi--squared $\chi^2/\nu=267.5/270$ and no prominent feature left in the spectral residuals (see Fig.~\ref{fig:sxp523_spectrum}). The photon--index and high--energy cut--off are measured to be $\Gamma=0.4^{+0.2}_{-0.1}$, $E_{\rm cut}=7.9^{+1.4}_{-0.9}$~keV, respectively. As can be seen in Fig.~\ref{fig:sxp523_spectrum}, the high--energy roll over is only evident above 10 keV. When ignoring the \nustar data above 10 keV, the spectrum can be adequately modeled by an absorbed power--law model with the photon index of $\sim$0.9, which is consistent with previous measurements from \textit{Suzaku} when the source was discovered during its outburst in 2012 \citep{wad13}. With the presence of the high--energy cut--off, the X-ray coverage above 10~keV is crucial for determining the true shape of the spectral distribution of accreting pulsars.

Only an upper limit is yielded regarding the absorption column density in the SMC, $N_{\rm H}^{\rm SMC}<3.5 \times10^{21}$ cm$^{-2}$. Previous reported absorption column density regarding \src are $N_{\rm H}^{\rm SMC}<1.8\times10^{22}$ cm$^{-2}$ in June and $N_{\rm H}^{\rm SMC}=2.3^{+0.7}_{-0.6}\times10^{22}$ cm$^{-2}$ in October measured by \textit{Suzaku} during its outburst in 2012, whereas lower absorption is found during observation at the low flux level \citep{wad13}. Our joint \EP and \nustar observation caught \src at the flux of $F_{\rm 0.2-10~keV}=(2.4\pm0.3)\times10^{-12}$~erg~cm$^{-2}$~s$^{-1}$ during the 2024 outburst, similar to its flux level in October 2012. These constraints of the column density during three epochs indicating that \src is located in a region with little absorption material in the SMC, the intrinsic absorption in \src is highly variable, and that low flux states of \src are driven by changes in accreting rate rather than increased absorption. Details about the joint \EP and \nustar observations and the best-fit parameters are listed in Table \ref{tab:jointobs}.

\subsection{NuSTAR Timing Analysis}
\label{sec:pulsation}

\begin{figure}
\centering
\includegraphics[width=0.48\textwidth]{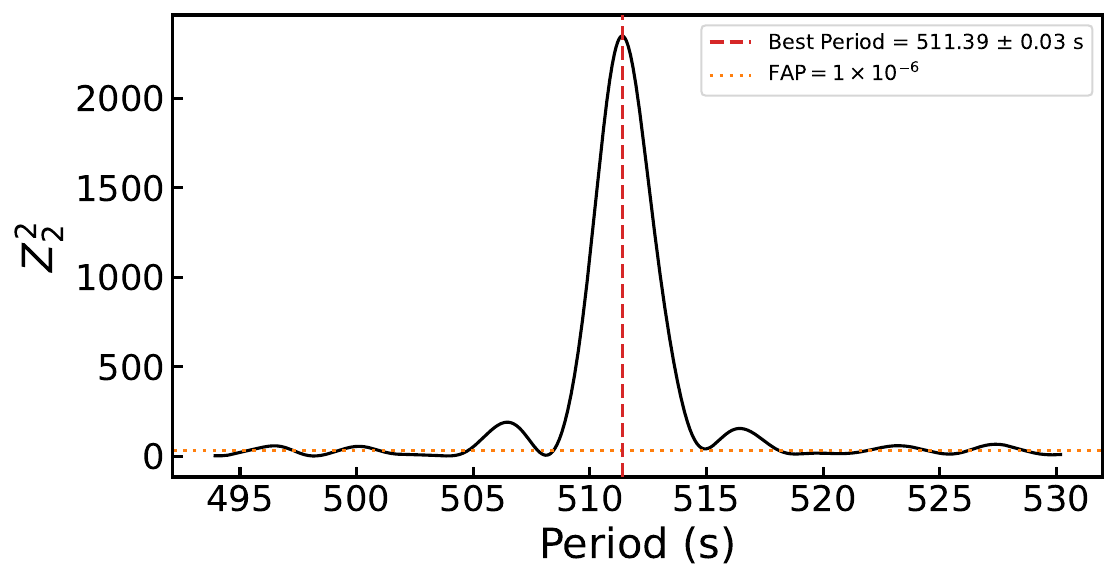}
\caption{Periodogram of the \src X--ray light curve. We combine the \nustar FPMA and FPMB light curves the in 3---30~keV energy range, and perform the $Z^2_2$ search to constrain the pulse period of \src. A period of 511.39~s is clearly detected. The orange dashed line marks the false--alarm--probability (FAP) at the $1\times10^{-6}$ level.}
\label{fig:period}
\end{figure}

\begin{figure}
\centering
\includegraphics[width=0.48\textwidth]{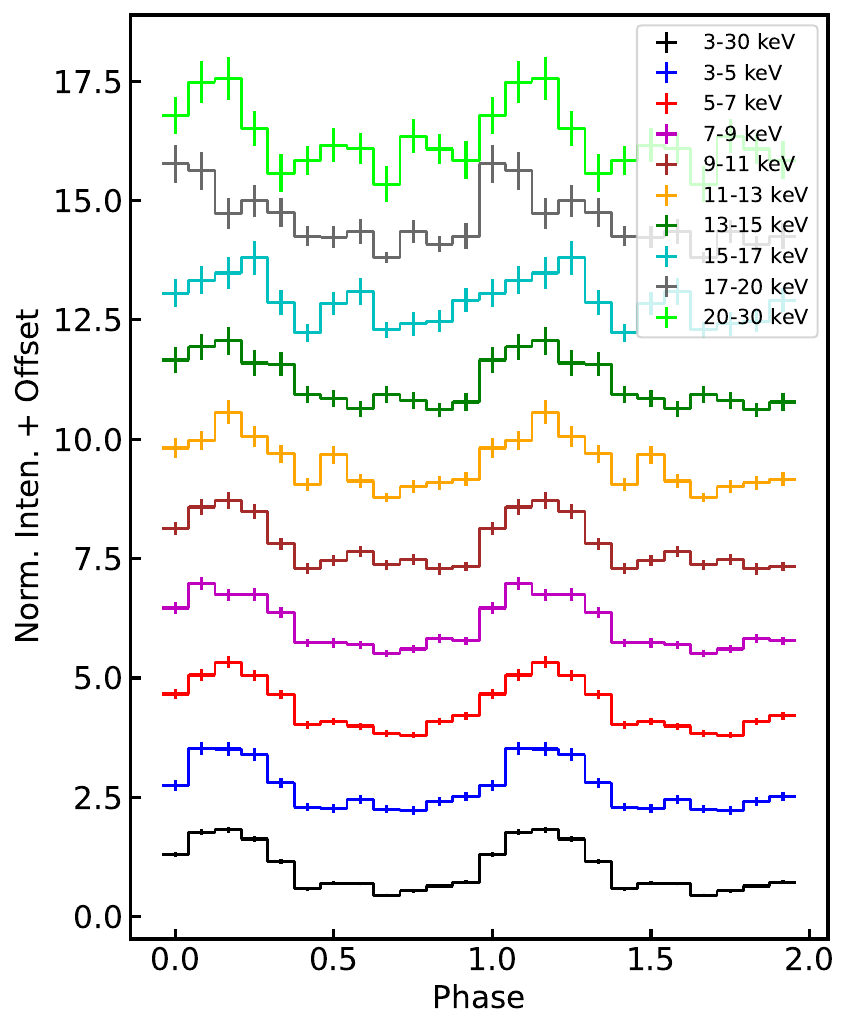}
\caption{The pulse profiles of \src in various X--ray energy bins. The light curves are folded with the measured period of 511.39~s based on the broadband (3---30~keV) data. Arbitrary offsets are added to each pulse profile for plotting clarity.}
\label{fig:efold}
\end{figure}

\begin{figure}
\centering
\includegraphics[width=0.48\textwidth]{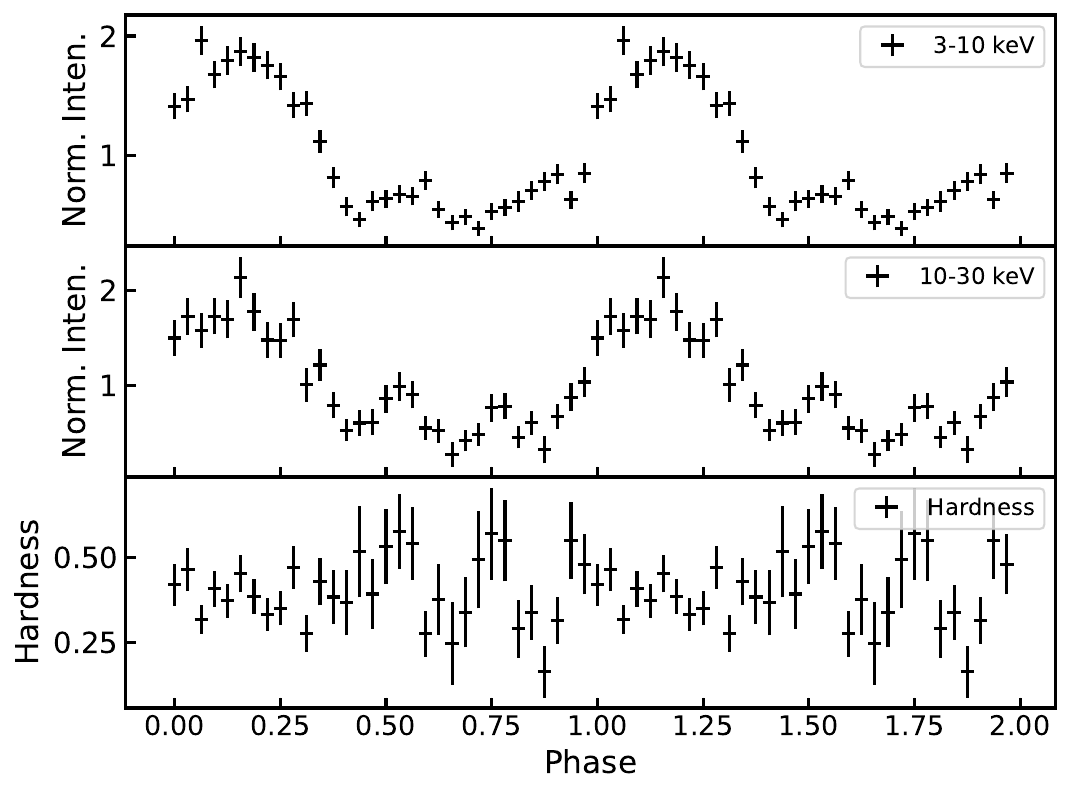}
\caption{The phase--folded light curves of \src in 3---10~keV (soft; \textit{upper panel}) and 10---30~keV (hard; \textit{middle panel}) bands. We calculate the spectral hardness at different phases (defined as the count ratio between the hard and the soft band; \textit{bottom panel}). }
\label{fig:hardness}
\end{figure}

To measure the pulsation period in the \nustar data, we consider both the FPMA and FPMB data and sum the barycenter--corrected, background--subtracted light curves from both instruments using the FTOOL {\sc lcmath}\footnote{\url{https://heasarc.gsfc.nasa.gov/docs/software/lheasoft/help/lcmath.html}}. We then perform the $Z^2_n$ search \citep{buccheri1983search} with n=2 on the summed light curve over the 300--900~s period range, which  detects periodicity by folding photon arrival times at trial periods and summing the squared amplitudes of the first two Fourier harmonics of the resulting phase distribution. We present the $Z^2_2$ periodogram in Fig.~\ref{fig:period}. The X-ray pulsation period is distinctly identified by the \nustar data, with a precise measurement of $511.39\pm0.03$~s ($\Delta~Z^2_2=1$, corresponding to a statistical confidence of approximately $\sim1\sigma$). Fig.~\ref{fig:efold} displays the \nustar light curves across various energy bands, all folded with a 511.39~s period to reveal the pulse profile. We observe a simple single-peak pulse profile with no significant variability with respect to energy within the \nustar band coverage. During the timing analysis, we derive the X--ray spectral hardness of the source by calculating the count ratio of the 10--30~keV (hard) over the 3--10~keV (soft) energy band, and find no significant variation of the spectral hardness throughout the pulse cycle (Fig.~\ref{fig:hardness}). 

\begin{figure}
\centering
\includegraphics[width=0.45\textwidth]{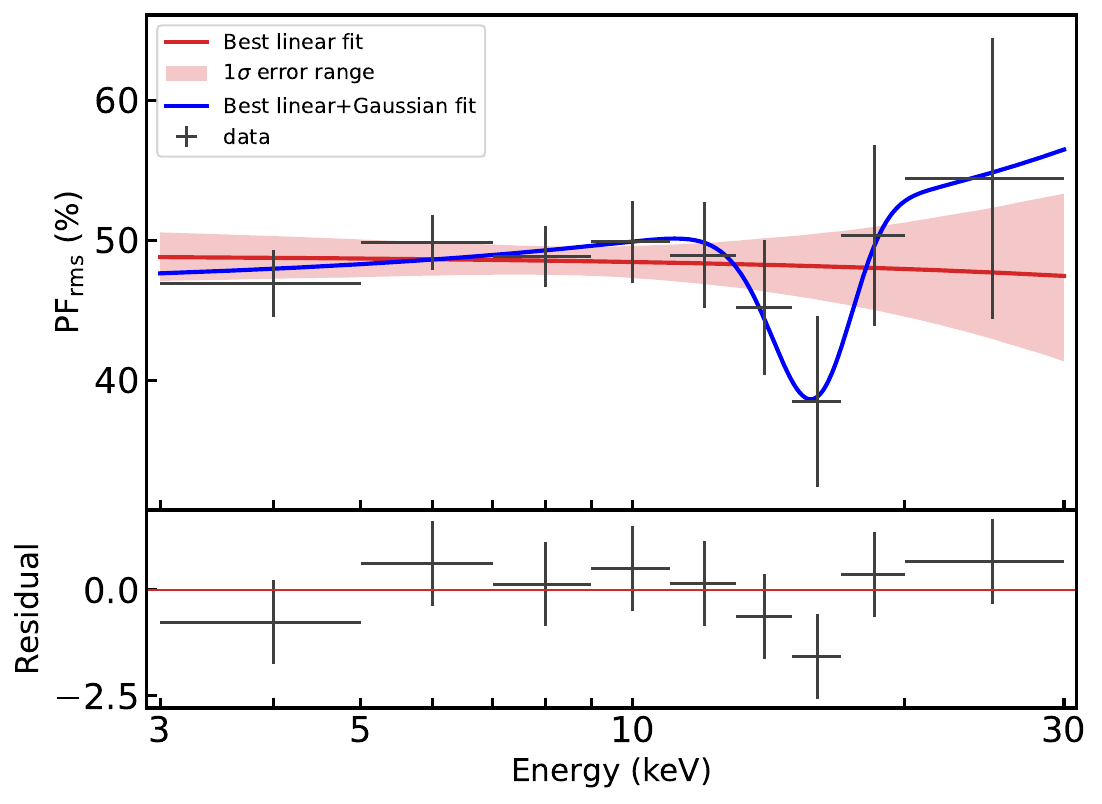}
\caption{\textit{Top}: The root-mean-square pulsed fraction (PF$_{\rm rms}$) of \src shown as a function of energy. The energy bins used for the calculations are the same as in Fig~\ref{fig:efold}. A dip in the pulsed fraction is observed at $\sim$16~keV. We show the best--fit linear model (red) and the corresponding 1$\sigma$ error range, and the best--fit linear+Gaussian model (blue). \textit{Bottom}: The residual (data minus model in unit of the data uncertainty $\sigma_{\rm rms}$) of the best linear fit. The $\sim$16~keV dip is $\sim1.6\sigma$ away from the linear continuum.}
\label{fig:pulsefrac}
\end{figure}

Furthermore, we calculate the root-mean-squared pulsed fraction (PF$_{\rm rms}$) of \src in various energy bands, with PF$_{\rm rms}$ defined as 
\begin{equation}
    {\rm PF}_{\rm rms}=\frac{\sqrt{\sum^N_{i=0}[(c_i-\bar c)^2-\sigma_{c_i}^2]/N}}{\bar c},
\end{equation}
where $c_i$ is the count rate in each phase bin, $\sigma_{c_i}$ is the standard deviation of $c_i$, $N$ is the phase bin number (here $N$=12), and $\bar c$ is the average count rate of the pulse profile. Fig.~\ref{fig:pulsefrac} shows the PF$_{\rm rms}$ derived for various energy bands (with the same choices of energy bands in Fig.~\ref{fig:efold}). The 68\% (1$\sigma$) uncertainty of each PF$_{\rm rms}$ point is assigned with a bootstrap method, in which we generate 1000 fake pulse profiles assuming Poisson statistics for counts registered in each phase bin. Then we calculate the PF$_{\rm rms}$ values of each fake profile, and derive the standard deviation from this Monte--Carlo sample. The pulsed fraction exhibits a subtle increasing trend with energy, aligning with the prevalent case known for X-ray pulsars \citep{lut09}, which is a natural outcome of the higher-energy photons coming from a more refined region within the accretion column. Furthermore, we find a dip in the PF$_{\rm rms}$ versus energy plot at $\sim$16~keV, and the physical implications of the dip are further discussed in Section~\ref{sec:discussion}. We find that the dip is independent from the choices of energy bins, and the instrumental background has no similar structures in the 10---20~keV band. A linear fit to the PF$_{\rm rms}$ results in $\chi^2$/d.o.f.=4.7/7, with the dip $\sim1.6\sigma$ away from the linear continuum. Meanwhile, adding a negative Gaussian to model the dip results in $\chi^2$/d.o.f.=0.7/4. Both fits suggest that the dip is not statistically significant ($<3\sigma$) and remains tentative.

\subsection{Multi--band Long--term Light Curves}
\label{sec:ltflux}
\begin{figure*}
    \centering
   \includegraphics[width=0.85\textwidth]{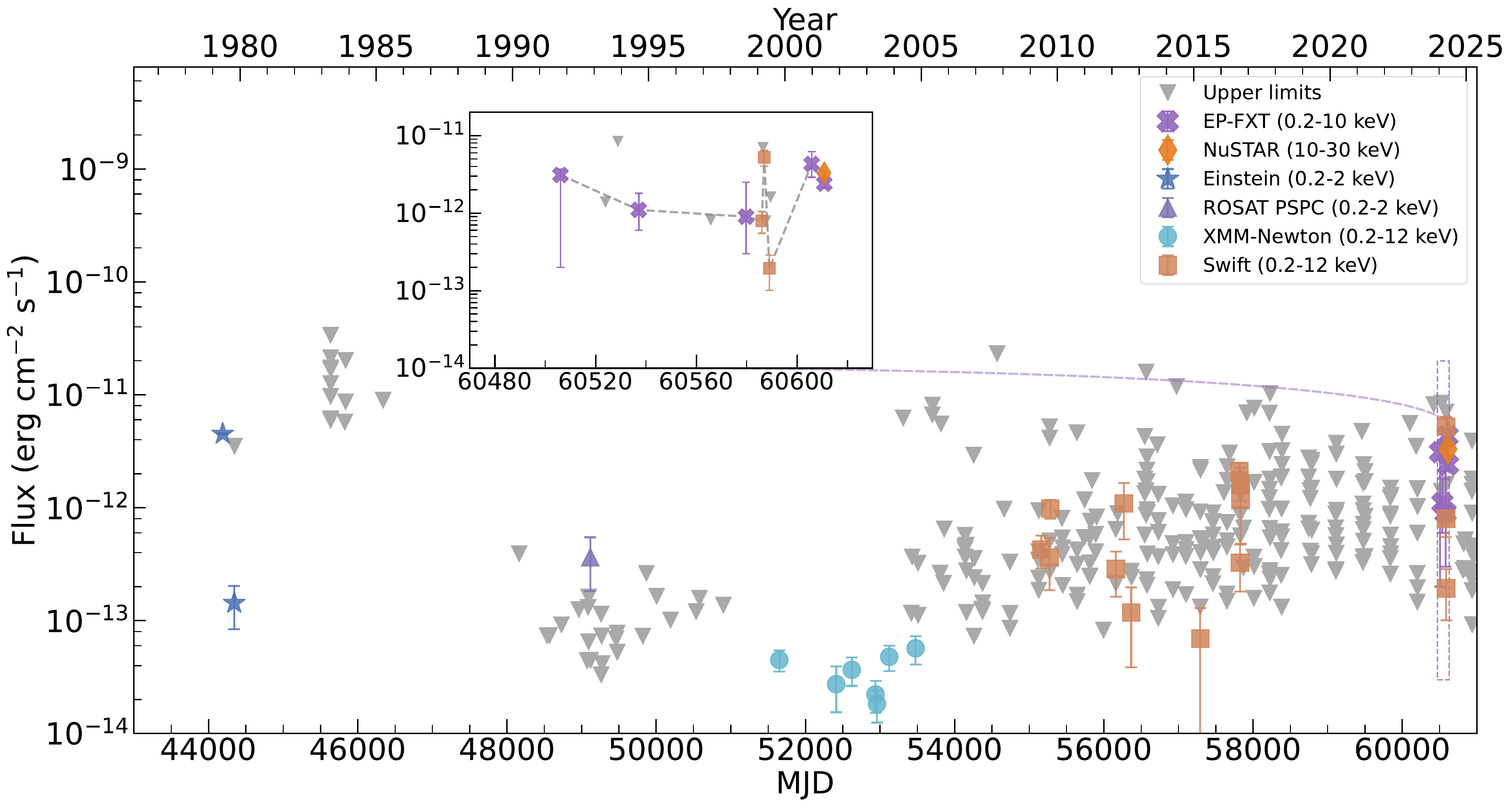}
   \caption[Long-term X-ray light curve of SXP 523]{Long-term X-ray light curve of SXP 523, compiled using data from multiple X-ray missions from 1977 to 2025, reveals a broad dynamic range of flux variability.  Gray triangles denote flux upper-limits from the observations yielding non-detections during quiescent episodes. The insert is a zoom-in plot of the light curve, highlighting the period around the joint \EP and \nustar observations during outburst of \src in 2024.}
    \label{fig:sxp523_lc}
\end{figure*}

 We used the HIgh-energy LIght curve GeneraTor (HILIGT)\footnote{\url{http://xmmuls.esac.esa.int/upperlimitserver/}} to generate the long-term X-ray light curve of \src (see Fig.~\ref{fig:sxp523_lc}), which compiles the detections and the upper limits from historical observations by multiple X-ray observatories. For simplicity, the source flux was estimated based on the net count rates by assuming a spectral shape with the power--law index $\Gamma=1.0$ and the absorption column density $N_{\rm H}=1\times$10$^{21}$ cm$^{-2}$. The upper limits were calculated at the 3$\sigma$ level. 
 
We also derive source flux and upper limits using the \EP-FXT monitoring data of the corresponding region of \src during 2024 and 2025. A cut-off in the high energy end is not required by spectral fitting below 10 keV, and the cut-off energy is known to modulate with source luminosity in accreting X-ray pulsars \cite[e.g.,][]{fur14, chh24}. Therefore, for simplicity, we model the monitoring \EPFXT spectra with an absorbed power--law model in the 0.2--10 keV band with C-statistics. Given that the absorption column density is known to vary significantly in \src as indicated in Section \ref{sec:spec}, we leave $N_{\rm H}^{\rm SMC}$ as a free parameter unless no constraint can be put on $N_{\rm H}^{\rm SMC}$ (in that case, as for EP OBSID 1190842833, we fix the parameter at $1.0\times10^{21}$~cm$^{-2}$). We consider observations with detection significance below 3$\sigma$ as non-detections, and calculate Bayesian upper limit on the source count rate for the flux in the 0.2--10 keV band using the statistical method in \citet{geh86} at the 3$\sigma$ confidence level, assuming the spectral shape of an absorbed power--law with $N_{\rm H}=1.0\times10^{21}$~cm$^{-2}$ and $\Gamma=1.0$. We then added the \EPFXT monitoring results and the joint \EP and \nustar detections to the historical observation data points in Fig. \ref{fig:sxp523_lc}. The best-fit parameters and upper-limits are listed in Table \ref{tab:monitor}. The absorption parameter is poorly constrained in all the \EP observations and only upper limits can be obtained. We find no evident variations in the photon-index within errors.

\begin{figure*}
    \centering
    \includegraphics[width=0.90\textwidth]{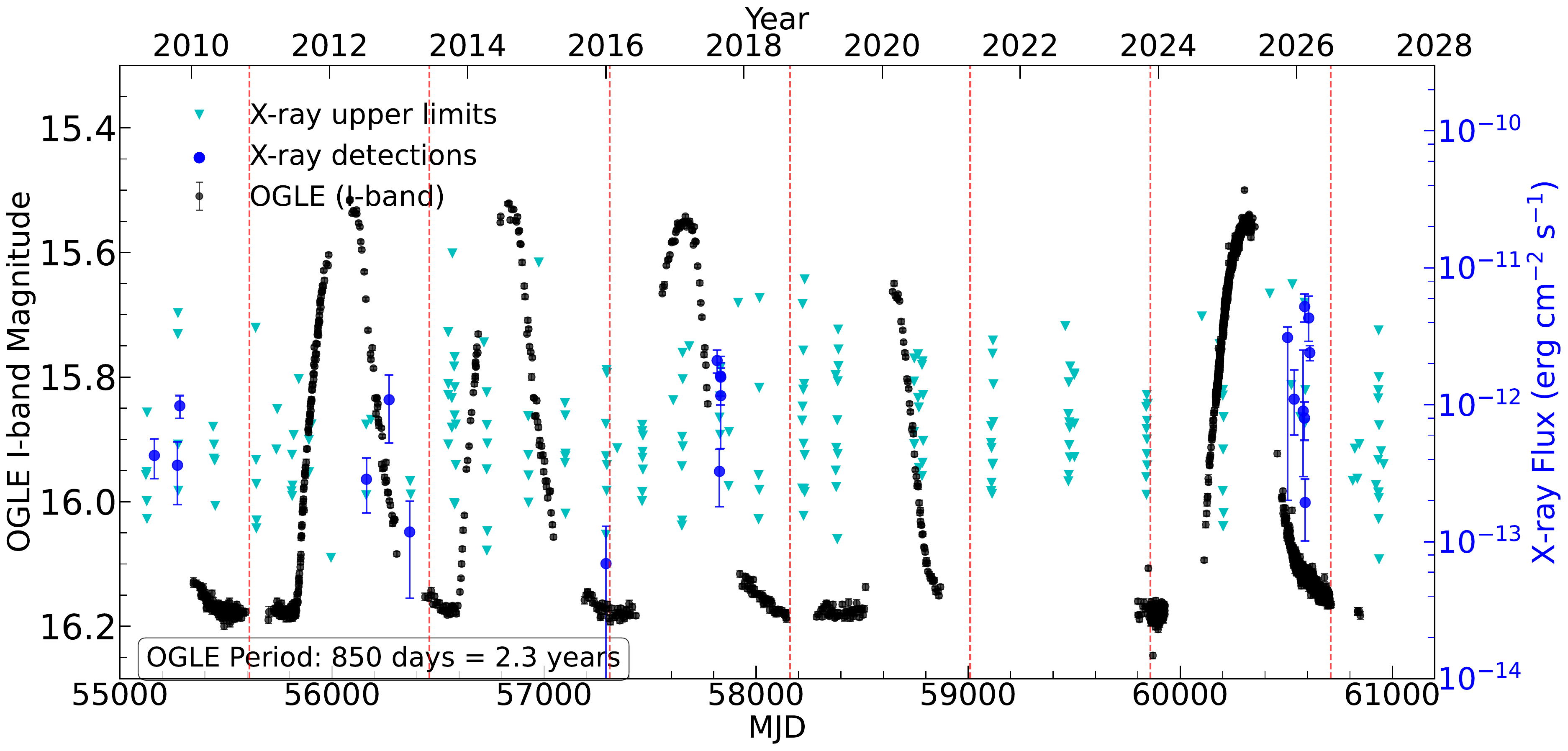}
    \caption{SXP 523 X-ray and OGLE-IV optical light curve. 
             The blue dots represent X-ray detections (combined from observations by \textit{Einstein, EXOSAT, HEAO-1, 
             ROSAT, Swift, XMM-Newton,} and \EPFXT). The black dots with error bars show the 
             OGLE I-band optical photometry data. The red dashed vertical lines indicate the valley 
             positions between the peaks of the optical light curve with a period of 850 days 
             (through the analysis--of--variance method; ANOVA). Cyan triangles indicate X-ray upper limits.}
    \label{fig:sxp523_lightcurve}
\end{figure*}

The optical/near-infrared counterpart to \src has been reported to be a Be-type star \citep[][]{stu13}. The Gaia DR3 position of the optical counterpart of \src is located at R.A.(J2000) = 15.6983 deg, Dec.(J2000) = -72.0809 deg, with Gaia photometry
magnitudes, G = $15.817\pm0.007$~mag, G$_{\rm BP}=15.57\pm0.02$~mag, G$_{\rm RP}=15.83\pm0.03$~mag, and is flagged as a variable source. The derived temperature in the Gaia DR3 catalogue \citep{GaiaDR3}, $T_{\rm eff}=24478^{+42}_{-65}$~K (1$\sigma$ confidence) is consistent with that of a Be star. 

We obtain the long-term I band light curve of \src from the X-Ray variables OGLE Monitoring (XROM) system\footnote{\url{https://ogle.astrouw.edu.pl/ogle4/xrom/xrom.html}} observed by the OGLE-IV Survey \citep{uda08}. In the first 11 years of the OGLE data (MJD 50628--54925), the source was in a quiescent mode (I$\sim$16.2 mag) as previously reported in \citet{stu13}. The optical counterpart of \src\ displays strong long-term variabilities (see Fig.~\ref{fig:sxp523_lightcurve}) with visually evident regular modulations in the OGLE-IV light curve. The strength of the flux modulation is about 90\% increase from its minimum to its maximum. The duty cycle is about 0.5, where the onset of a burst is defined as the moment when the flux rises from the valley to reach 45\% of its peak value—essentially about halfway to the maximum. Such large amplitude quasi-cyclic activity has also been found several Galactic BeXRBs, e.g., 4U 0115+63 \citep{reig07}; SAX J2103.5+4545 \citep{kzl09}; and it is classified as one of the characteristics for Type 1 sources in a recent systematic study of the optical light curves of HMXBs in the SMC, where six such sources are found among a sample of 111 \citep{treiber2025two}. It is in general attributed to the state of the circumstellar disc around the Be star companion, possibly involving disc warping, tilting, and precessing \citep{reig07}. There is evidence for a correlation between the X-ray and optical activities of \src based on several X-ray outbursts previously detected by \swift overlapping with the OGLE monitoring light curve (see Fig.~\ref{fig:sxp523_lightcurve}), although more X-ray detection data points are required for confirmation.

\begin{figure}
\centering
\includegraphics[width=0.48\textwidth]{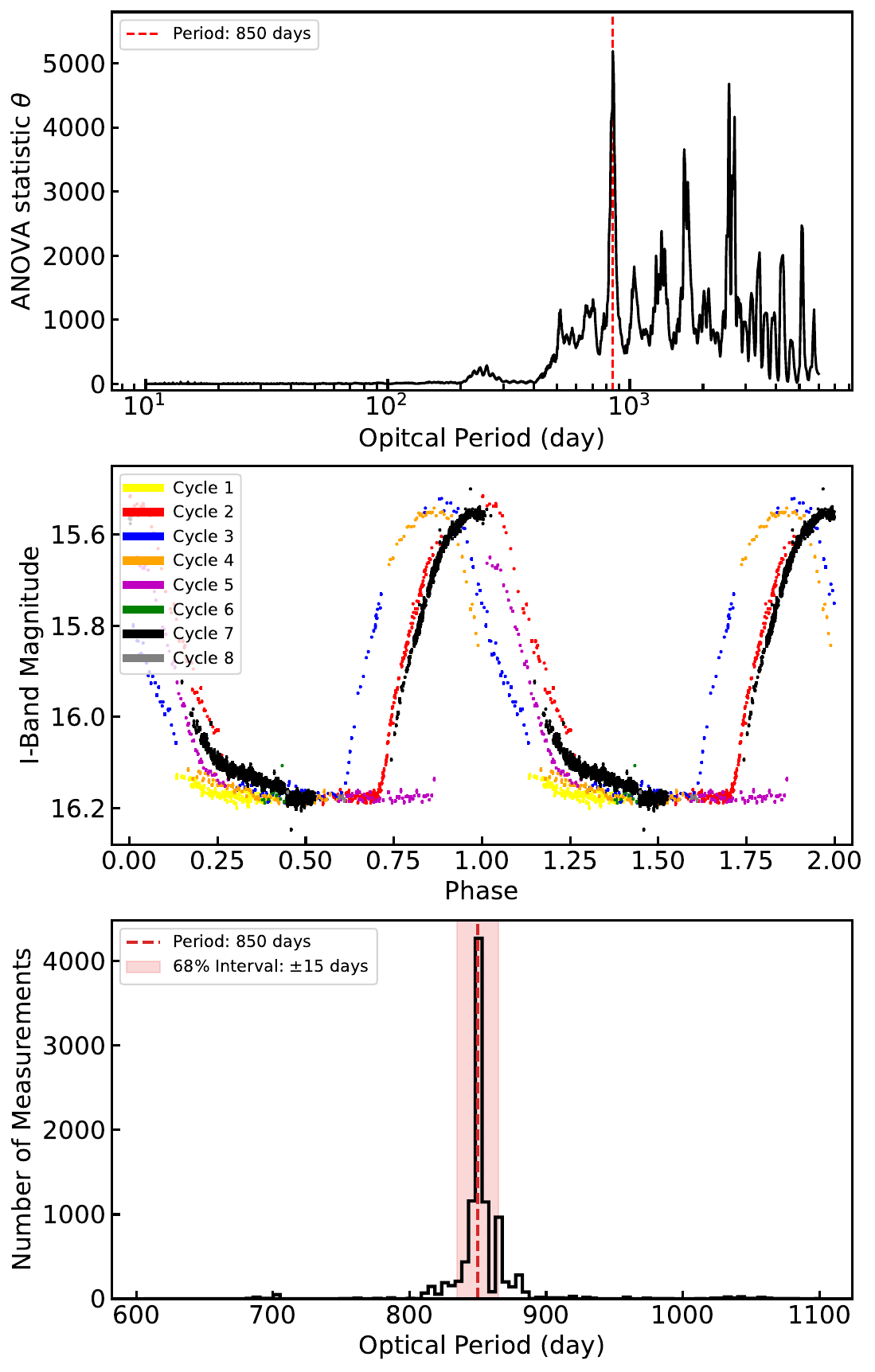}
\caption{\textit{Upper panel}: ANOVA periodogram of the \src long term OGLE I--band light curve. The optical data shows a periodic modulation with an 850--day period. \textit{Middle panel}: The OGLE light curve folded with an 850--day period, spanning 8 cycles. Observations are colour--coded by their cycle number since MJD~55000. The brightening state drifts by $\sim$0.1 in phase between cycles. \textit{Bottom panel}: The 68\% error range of the measured period. We estimate the period uncertainty via the block--bootstrapping method. By generating 10000 synthetic light curves, we find that 68\% of the measured periods lie within the range of 850$\pm$15~days.}
\label{fig:optical}
\end{figure}

To statistically determine the periodicity in the OGLE light curve, we use the analysis--of--variance method (ANOVA; \citealt{schwarzenberg1996fast}), which generalises the Lomb--Scargle method \citep{lomb1976least,scargle1982studies} without invoking the assumption that the data is made of a sum of sinusoidal wave forms. We find a periodic signal of 850 days (Fig.~\ref{fig:optical}), in which case the OGLE light curve above quiescence spanning the last two decades can be divided into 8 cycles. When folded to the 850--day period, the light curve clearly reveals that the brightening state shifts by $\sim$0.1 in phase between cycles. With the presence of this intra-cycle correlation in the data, we estimate the period uncertainties using a block bootstrap method. Specifically, we divide the OGLE light curve into 14 blocks of varying lengths, with the divisions based on the invisibility gaps (>50~days) between consecutive observations. Then we build the synthetic light curves by randomly drawing blocks with replacement by 14 times. We generate 10000 such synthetic light curves and search for the strongest periodic signal in each light curve through the ANOVA approach. We find that 68\% of the realisations have measured period values lying within the range of 850$\pm15$~days, which we quote as our measured optical period of \src and its corresponding 1$\sigma$ error. We discuss possible physical origins of the phase shifts in Section \ref{sec:discussion}. 

\begin{figure}
\centering
\includegraphics[width=0.48\textwidth]{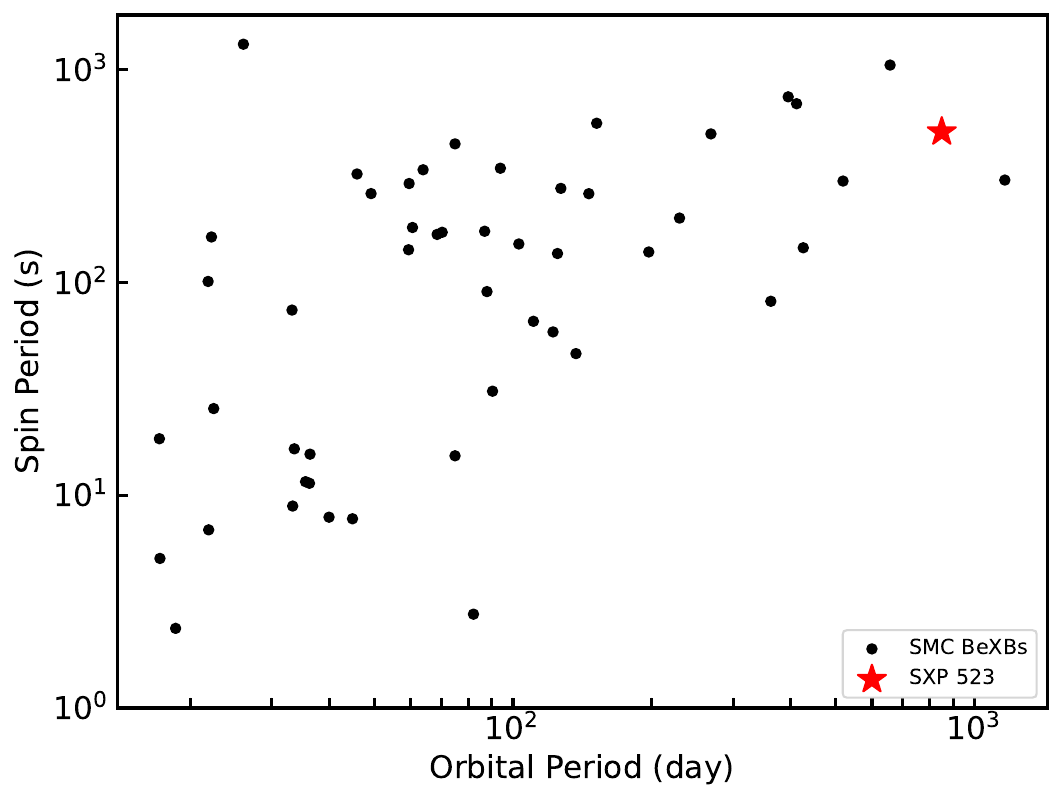}
\caption{Corbet diagram for BeXRBs in the SMC with known orbital periods and spin periods. The BeXRBs data are taken from \citealt{gaudin2024discovery} and the references therein. Our measurement for \src is highlighted by a red star symbol, assuming the optical periodic modulation is led by the orbital motion of the binary.}
\label{fig:corbet}
\end{figure}

\section{Discussion}
\label{sec:discussion}
Based on the broadband spectral analysis of the \EP and \nustar data, we measured the cut--off energy of \src in the hard X-ray band, $E_{\rm cut}=7.9^{+1.4}_{-0.9}$~keV. The value is positioned at the lower end of the distributions for accreting X-ray pulsars, typically spanning from about 5 to 30 keV \citep[e.g.,][]{kri15}. A similar cut--off energy has been measured in several Be/X-ray pulsar transients recently found in the SMC, e.g., SXP 4.78 \citep{sem19} and SXP 341.7 \citep{yang26}. The high energy cut--off is linked to the temperature of the electrons in the accretion column via Comptonization, therefore a low value indicates that the electrons are relatively cool and Compton cooling is efficient in removing energy from the electrons. The cut--off energy is known to be correlated to the source luminosity, with $E_{\rm cut}$ rising with $L_{\rm x}$ until a critical luminosity, $L_{\rm crit}$, after which it begins to decrease, signalling the transition between sub-critical and super-critical accretion regimes. The transition across $L_{\rm crit}$ is accompanied by fundamental changes in the accretion geometry \citep{shap75,bas76,mus22}. In the super-critical regime, radiation-dominated shock stands high above the surface building an optically thick accretion column, and photons diffuse out through the sides of the column (``fan'' beam pattern); whereas, under sub-critical accretion, material falls directly onto the neutron star surface and creates a compact hotspot, and radiation escapes upward roughly parallel to the magnetic field (``pencil'' beam pattern). Super-critical X-ray pulsars typically show energy-dependent pulse profiles that transition from complex, double- or multi-peaked shapes at low energies to simpler, single-peaked shapes at high energies, while sub-critical sources often show a single, narrow peak across energies \citep[][and references within]{pott26}. From the joint \EP and \nustar observations, we estimate the bolometric luminosity of \src during the outburst (utilizing the absorption corrected flux in the 0.1--–100 keV band and the measured SMC distance of 62 kpc from \citet{gra20}) to be $L_{\rm bol}\approx2.2\times10^{36}$~erg~s$^{-1}$. The value is below the typical critical luminosity of accreting X-ray binaries, along with the low cut--off energy and the simple pulse profile, suggesting \src remained in the sub-critical regime during its 2024 outburst.

Regarding the long-term evolution in the spin period, \citet{yang17} present a comprehensive library of X-ray pulsars in the SMC, constructed from the complete archival observations of three major X-ray telescopes—\textit{XMM-Newton}, \textit{Chandra}, and \textit{RXTE}—spanning the period from 1997 to 2014. From their analysis of long-term period derivatives of 65 known SMC pulsars, \src is one of the 30 pulsars that display no significant net change, suggesting that it may be near spin equilibrium. However, the precision of the spin period derivative of \src derived from 9 out the 552 \textit{RXTE} observations is poor, $\dot{P} = (-1.8 \pm 2.1) \times 10^{-3} \text{ s day}^{-1}$. The statistical uncertainties of any phase variability could be underestimated due to timing noise or background uncertainty. As noted in \citet{yang17}, several archived observations of \src by \textit{XMM-Newton} and \textit{Chandra} did not yield a periodicity detection, owing to the low flux of \src during those exposures. Therefore, an additional spin measurement with a tightly constrained value over a longer temporal baseline is necessary to confirm this result. In this work, we obtain an updated measurement of the spin period of \src in 2024 as $P_{\rm spin}=511.39\pm0.03$~s. Considering that the \textit{Suzaku} observation back in 2012 yielded a slower spin of $P_{\rm spin}=522.3\pm0.1$~s \citep{wad13}, we derive a constraint on the average neutron star spin-up rate of \src to be ${\dot{P}} = (-2.49 \pm 0.03) \times 10^{-3} \text{ s day}^{-1}$. Our findings present an updated measurement of the spin period for \src,  refining the earlier value reported by \citet{yang17}, and is precise enough to discriminate between the spin-down and spin-up scenarios.

Our timing analysis of \nustar data reveals a tentative ($\sim1.6\sigma$) dip in the PF$_{\rm rms}$ spectrum. Similar dips at various energy bands in PF$_{\rm rms}$ have been observed in other pulsar systems \citep[][e.g.,]{tsygankov20074u,wang2022timing,ferrigno2023energy,maniadakis2025spin}. The physical origin of such PF$_{\rm rms}$ dips is unclear yet. One prevailing candidate is the cyclotron resonant scattering feature (CRSF; see, e.g., \citealt{staubert2019cyclotron}, for a review). Notably, 4U~0115+63 is also observed to have CRSFs at $\sim$16~keV when the luminosity is similar to \src ($\sim1\times10^{36}$~erg~s$^{-1}$; e.g., \citealt{nakajima2006further}). Usually, CRSFs will result in absorption features at the corresponding energy in phase--averaged spectra, but we do not find such absorption features in the \nustar spectra. Recently, \citet{ambrosi2026elusive} find no apparent CRSF absorption lines in the phase--averaged spectrum of 4U~1901+03 while the PF$_{\rm rms}$ reveals CRSF--like features. They find that in such a case a CRSF absorption component can still be inferred through Bayesian analysis. Following \citet{ambrosi2026elusive}, we use the BXA package (Bayesian X--ray Analysis; \citealt{buchner2014x}) to search for absorption lines in the phase--averaged energy spectrum. We find that while the data can be well--explained by an absorbed cut--off power--law plus a Gaussian absorption line with centroid energy $\sim16$~keV (\texttt{TBabs*TBvarabs*gabs*cutoffpl}), the absorption component is not statistically significant (i.e., no significant improvement to the goodness--of--fit by adding the absorption to the continuum model). As studies have found that the CRSF absorption could be phase--dependent \citep[e.g.,][]{beri2021evolution,maniadakis2025spin}, we also perform the same test of absorption features on phase--resolved spectra. We divide the data into four phase bins (the primary peak, the primary falling flank, the secondary peak, and the primary rising flank phase, with boundaries [0, 0.3, 0.45, 0.65, 1.0] in phase), and generate the phase--resolved spectra accordingly. No absorption components are statistically significant in any one of the phase--resolved spectra.

Therefore, in the case of \src, it is not possible to constrain the CRSF absorption in the phase--averaged spectrum, nor in the phase--resolved spectra. One possible explanation for this absence of absorption is that the spectral signal--to--noise ratio is not enough, since the spectral variation caused by the CRSF absorption could be $\lesssim20\%$ \citep[e.g.,][]{roy2024luminosity}. Meanwhile, the coincidence of the continuum roll--over and the CRSFs in the 10---20~keV band also makes it difficult to distinguish between the broad ($\sigma_{\rm gaussian}\gtrsim1$~keV) CRSF absorption and the residual curvature in the pulsar continuum when using a simple cut--off power--law as the continuum model.

CRSFs provide a direct means of probing the strong magnetic field near the neutron star surface. The surface magnetic field $B_{12}$, expressed in units of $10^{12}$~Gauss, can be estimated using the CRSF energy $E_{\rm cyc}$ in keV via $B_{12}\approx(1+z)E_{\rm cyc}/11.57$, where $z$ denotes the gravitational redshift in the scattering region. Adopting a typical value of $z=0.3$ at the neutron star surface, and assuming $E_{\rm cyc}=16$~keV, we derive a magnetic field strength of $1.8\times10^{12}$~G for \src. One caveat in this method is that, as discussed above, the CRSF energy cannot be constrained spectroscopically, and is assumed to coincide with the dip in the PF$_{\rm rms}$. In addition, for an approximate estimate, assuming that \src was accreting in the sub-critical regime during the joint \EP and \nustar observation and  utilizing a relation of the critical luminosity with the neutron star surface magnetic field\footnote{The critical luminosity is derived to be $1.5 \times 10^{37} B_{12}^{16/15}$ erg~s$^{-1}$ in \citep{bec12}. Here we estimate the bolometric luminosity of \src based on its absorption corrected flux in the 0.1––100 keV band.}, we obtain a lower limit for the magnetic field as B > $1.6\times10^{11}$ G, consistent with the value inferred from the potential CRSF feature. To date, only a few BeXRBs in the SMC are known to exhibit CRSF features (including tentative detections): SMC X-2 \citep{Jaisawal2023}, SXP 15.3 \citep{Maitra2018}, and eRASSU J012422.9−724248 \citep{yang26}. Given the stringent requirements on spectral quality, such measurements remain generally challenging for extragalactic sources, and the pulsed fraction method may serve as a practical complementary approach for estimating magnetic field strengths.

The long term X-ray light curve of \src in Figure \ref{fig:sxp523_lightcurve} reveals that \src has undergone multiple outbursts over the past few decades. Prior to the most recent one in 2024, \src exhibited relatively faint outbursts in 2009, 2013, and 2017, as detected through regular \swift monitoring observations. Before the discovery by \swift, \src was also detected by various X-ray missions. In 1984, a giant outburst was caught near the region of \src by an \textit{EXOSAT}/ME observation, with the peak X-ray luminosity exceeding $\sim$10$^{38}$~erg~s$^{-1}$ from the measurements yielded by the HILIGT tool, approaching the Eddington limit for a neutron star. The weaker outbursts are characteristic of Type I eruptions commonly seen in BeXRBs, typically reaching luminosities of 10$^{36}$--10$^{37}$~erg, whereas the giant event should be classified as a Type II outburst. However, we caution that given that \textit{EXOSAT}/ME is a non-imaging instrument and due to the high density of X-ray transients in the SMC, it is possible that the giant outburst had a separate origin from \src. From the long term X-ray monitoring data, \src was in a relatively long quiescent state between 2000 and 2005, with an X-ray luminosity of approximately $\sim$$10^{34}$~erg~s$^{-1}$, as inferred from the \xmm observations. Since that period, the source appears to have transitioned into a phase of semi-regular Type I outbursts as shown by the  regular \swift monitoring of the SMC. 

The optical flares of \src are extremely strong with large amplitude ($\Delta\sim$0.7 mag) separated by relatively short intervals with stable low flux, similar to the cases reported from SXP~305 \citep{laz19} and from the particular high-mass X-ray binary XMMU J010331.7--730144 \citep{mon20}. SXP~305 is also characterised as Type 1 in \citet{treiber2025two}, like SXP~523. Furthermore, the high duty cycle of the outbursts disfavours the possibility of a highly eccentric orbit for the binary system. The optical light curve also shows cycles in which no corresponding X-ray flares are present, and the maxima of the optical outbursts precede the X-ray peaks by roughly 200 days (see Fig.~\ref{fig:sxp523_lightcurve}). Consequently, it is improbable that the optical outbursts are produced by reprocessing of central X-ray illumination. The joint optical and X-ray behaviour could be interpreted within the framework of the decretion disc model \citep[e.g.,][]{lee1991viscous,Okazaki2001,okazaki2002viscous,Coe2015,panoglou2016discs}, in which the neutron star serves as a perturbing companion that truncates and deforms the decretion disc of the Be star.  The orbital modulated distortion of the disc at large radii produces the
optical quasi–periodic outbursts, while only in some cycles does this distortion extend enough material sufficiently close to the neutron star to trigger X-ray flares.
 
In the decretion disc scenario, the phase drifts (\textit{middle panel} in Fig.~\ref{fig:optical}) are naturally produced by the decretion disc with superorbital variability. Both theoretical and observational studies support the superorbital variability of the disc in BeXRBs, including disc precession \citep[e.g.,][]{martin2011tidal,moritani2013precessing,martin2014giant,martin2024disc,suffak2025investigating} and density change \citep[e.g.,][]{okazaki2002viscous,mcgowan2003stability,rajoelimanana2011very,panoglou2016discs}. Each optical cycle then samples the disc at a certain phase of the superorbital variation. In particular, studies show that the disc--driven, quasi--periodic, X--ray outbursts of EXO~2030+375 have their X--ray peaks drift in phases, which could be explained by a precessing, eccentric disc \citep[e.g.,][]{huang2025orbital}. The phase drifts in the optical light curve we observed in \src (Fig.~\ref{fig:optical}) could be a reminiscence of the EXO~2030+375 X--ray outbursts. It is possible that, as a disc precesses while not aligned to the binary orbital plane, the neutron star encounters the disc each time at a different point of orbit close to the periastron, which causes the optical peak leading or lagging the periastron in phase.

Alternatively, the observed quasi--periodic variation of \src with $P_{\rm optical}=850\pm15$~days could itself arise from the superorbital disc variability. Many BeXRBs show long--term quasi--periodic variation at timescales from hundreds to thousands of days, while different from their measured orbital periods \citep[e.g.,][]{mcgowan2008optical,rajoelimanana2011very,bird2012periodicities,rajoelimanana2016orbital,vasilopoulos2016multi,townsend2020orbital}. Disc variability like precession and density variation has been proposed to explain such superorbital periodicity. Studies have found possible correlations, with large uncertainties, between the binary orbital period and the disc superorbital period \citep[e.g.,][]{rajoelimanana2011very,townsend2020orbital}. Following such correlations, we would expect that in the case of \src, if the $\sim850$~day modulation is associated with the disc superorbital variation period, then the orbital period of the binary should be $\lesssim10^2$~days. However, we could not find significant signals at similar periods in the optical light curve of OGLE--IV (Fig.~\ref{fig:optical}). \citet{treiber2025two} searched in the period range 20---200~days and found a period of 129.52~days in the detrended light curve combining OGLE--II, III, and IV for \src (the $\Delta~0.7$~mag high--amplitude outbursts only start at the end of OGLE--III; see Fig.~A.1 in \citealt{treiber2025two}). We confirm this periodicity by detrending the combined light curve following the same procedure in \citet{treiber2025two} (which suppresses the $>$400~days periods), and performing the ANOVA analysis. A number of pulsar binaries, e.g., SXP~6.85 and SXP~11.48, do show similar optical outbursts of long periods ($>500$~days) while they have well--established short orbital periods ($<50$~days; \citealt{townsend2011theorbital,townsend2011ontheorbital,treiber2025two}). Therefore, if the superorbital disc variability is solely responsible for the observed optical periodicity of 850~days, then the orbital motion should not have significant impact on the optical periodicity during the time of OGLE--IV. 


Meanwhile, outstandingly long orbital periods ($>500$~days) have also been found in a small number of X-ray pulsars, e.g., GX 1+4 ($1160.8\pm12.4$~days; \citealt{hin06}), SXP 1062 ($656\pm2$~days; \citealt{schmidtke2012probable,ser17}), SXP 305 ($\sim$1160--1180~days \citealt{laz19}), and 3XMM J051259.8-682640 ($\sim$1350~days; \citealt{hab17}). Evidence for such long orbital periods has also been found from several BeXRBs binaries currently lacking X-ray pulse detections, e.g., Swift J010745.0-722740 ($1180.0\pm0.3$~days; \citealt{maggi2014swift,vasilopoulos2017detection,sch21}) and XMMU J010331.7--730144 ($\sim$1200~days; \citealt{mon20}). For long period binary systems, it is likely that the neutron star only tidally interacts with the outer part of the circumstellar disc at its periastron passage, where the gas density is low, therefore causing faint X-ray outbursts or frequently missed outbursts in the X-rays. In this sense, the evidence of the high--amplitude optical outbursts accompanying the X--ray outbursts supports that the $P_{\rm optical}=850\pm15$~days could be the orbital period of the binary, while the X-ray datasets are too sparse to enable decent orbital measurements. 

By assuming that the optical quasi--periodic modulation found in the OGLE light curve is due to the binary orbital motion, we can get an estimate of the binary orbital period as $P_{\rm orb}=850\pm15$~days based on the optical monitoring light curve. Combined with the neutron star spin period measured in this work, $P_{\rm spin}=511.39\pm0.03$~s, we find that \src lies at the upper-right corner of the Corbet diagram (\citealt{Corbet1986}; Fig.~\ref{fig:corbet}), consistent with the case for BeXRBs taking into account some intrinsic scattering of the $P_{\rm orb}$--$P_{\rm spin}$ correlation (while a possible $P_{\rm orb}=129.52$~days also fits in). If the orbital outbursts are indeed confirmed to be orbital modulated, \src would have one of the largest orbital period detected so far among known Be/X-ray pulsars in the SMC \citep{yang17}, second only to SXP 305 ($\sim$1160---1180~days; \citealt{laz19}).

To distinguish between these candidate scenarios of optical periodicity, it will be necessary to employ future high-sensitivity X-ray monitoring in conjunction with optical spectroscopy to gain more detailed understanding regarding the evolution of the decretion disc. Especially, a well-sampled X-ray monitoring light curve covering multiple outbursts could be essential, as orbital periodicities are notoriously difficult to be uniquely determined with optical data. With \EP-WXT, which has order-of-magnitude improvement in sensitivity compared with previous generation of all-sky X-ray monitors, it is promising to efficiently identify more X-ray binary systems with wide orbits or under other insufficient accretion modes from the binary configuration, which tend to display faint X-ray outbursts.

\section{Conclusion}
In this work, we present the results from the broadband X-ray analyses of \src during its recent outburst in 2024, complemented by insights from its multi-mission X-ray and long-term optical light curves. Through \nustar timing analysis, we derive a refined and updated spin measurement, confirming that \src  has undergone a sustained spin-up trend spanning over a decade. Our broadband X-ray spectral modeling revealed a hard photon index and a low cut--off energy for the high-energy end of the spectra, indicative of a low electron temperature resulting from accretion in the sub-critical regime. In addition, we identify a potential CRSF manifested as a dip in the pulsed fraction versus energy plot at $\sim$16 keV, although this feature is tentative ($\sim1.6\sigma$) and not prominently detected in the X-ray spectra. Furthermore, we identify an exceptionally strong $\sim$850 d modulation in the OGLE optical monitoring light curve, which may be correlated with its X-ray activity. If the $\sim$850 d modulation is attributed to the orbital period, \src would rank among the Be/X-ray pulsars with the longest orbital periods, potentially accounting for its relatively low X-ray flux during Type I outbursts, but a super-orbital origin is also possible. Based on the long-term monitoring light curve by various X-ray missions, \src appears to have settled into semi-regular Type I outbursts over the past two decades. Future high-sensitivity X-ray monitoring, combined with optical spectroscopy studies, will be crucial for a more comprehensive understanding of the nature of \src. 

\section*{Data Availability}
The EP data will be shared on reasonable request to the corresponding author. The NuSTAR, Swift, and other X-ray data are publicly available from the data archive of HEASARC (https://heasarc.gsfc.nasa.gov/). The OGLE-IV data is publicly available from the OGLE online photometric databases (https://ogledb.astrouw.edu.pl/~ogle/photdb/).

\section*{Acknowledgements}
This research is supported by the National Science Foundation of China through grants NSFC-12521005. Y.X. acknowledges funding by the Hundred Talents Programme of the Chinese Academy of Sciences. We thank our research intern students, Yuhang Li, Boqin Yang,
and Wenjie Yao, from Beijing Dongzhimen High School for their participation and contribution to this study. This work is based on observations conducted by \nustar and \fullEP, and makes use of the data from the OGLE project. We thank the \nustar PI for approving the DDT proposal, and the NuSTAR SOC for  their prompt execution of the observation. This work is based on data obtained with the \fullEP, a space mission supported by the
Strategic Priority Program on Space Science of the Chinese Academy of Sciences, in collaboration
with the European Space Agency, the Max-Planck-Institute for extraterrestrial Physics (Germany), the
Centre National d'{\'E}tudes Spatiales (France).





\bibliographystyle{mnras}
\bibliography{MNRAS_tex}

@ARTICLE{coe20,
       author = {{Coe}, M.~J. and {Kennea}, J.~A. and {Evans}, P.~A. and {Udalski}, A.},
        title = "{Swift J004427.3-734801 - a probable Be/white dwarf system in the Small Magellanic Cloud}",
      journal = {\mnras},
         year = 2020,
        month = sep,
       volume = {497},
       number = {1},
        pages = {L50-L55},
          doi = {10.1093/mnrasl/slaa112},
archivePrefix = {arXiv},
       eprint = {2005.02891},
 primaryClass = {astro-ph.HE},
       adsurl = {https://ui.adsabs.harvard.edu/abs/2020MNRAS.497L..50C}
}

@ARTICLE{stu12,
       author = {{Sturm}, R. and {Haberl}, F. and {Pietsch}, W. and {Coe}, M.~J. and {Mereghetti}, S. and {La Palombara}, N. and {Owen}, R.~A. and {Udalski}, A.},
        title = "{A new super-soft X-ray source in the Small Magellanic Cloud: Discovery of the first Be/white dwarf system in the SMC?}",
      journal = {\aap},
         year = 2012,
        month = jan,
       volume = {537},
          eid = {A76},
        pages = {A76},
          doi = {10.1051/0004-6361/201117789},
archivePrefix = {arXiv},
       eprint = {1112.0176},
 primaryClass = {astro-ph.HE},
       adsurl = {https://ui.adsabs.harvard.edu/abs/2012A&A...537A..76S}
}

@ARTICLE{mar25,
       author = {{Marino}, A. and {Yang}, H.~N. and {Coti Zelati}, F. and {Rea}, N. and {Guillot}, S. and {Jaisawal}, G.~K. and {Maitra}, C. and {Ness}, J.-U. and {Haberl}, F. and {Kuulkers}, E. and {Yuan}, W. and {Feng}, H. and {Tao}, L. and {Jin}, C. and {Sun}, H. and {Zhang}, W. and {Chen}, W. and {van den Heuvel}, E.~P.~J. and {Soria}, R. and {Zhang}, B. and {Weng}, S.-S. and {Ji}, L. and {Zhang}, G.~B. and {Pan}, X. and {Lv}, Z. and {Zhang}, C. and {Ling}, Z.~X. and {Chen}, Y. and {Jia}, S. and {Liu}, Y. and {Cheng}, H.~Q. and {Li}, D.~Y. and {Gendreau}, K. and {Ng}, M. and {Strohmayer}, T.},
        title = "{Einstein Probe Discovery of EP J005245.1{\ensuremath{-}}722843: A Rare Be─White Dwarf Binary in the Small Magellanic Cloud?}",
      journal = {\apjl},
         year = 2025,
        month = feb,
       volume = {980},
       number = {2},
          eid = {L36},
        pages = {L36},
          doi = {10.3847/2041-8213/ad9580},
archivePrefix = {arXiv},
       eprint = {2407.21371},
 primaryClass = {astro-ph.HE},
       adsurl = {https://ui.adsabs.harvard.edu/abs/2025ApJ...980L..36M}
}

@ARTICLE{shap75,
       author = {{Shapiro}, S.~L. and {Salpeter}, E.~E.},
        title = "{Accretion onto neutron stars under adiabatic shock conditions.}",
      journal = {\apj},
         year = 1975,
        month = jun,
       volume = {198},
        pages = {671-682},
          doi = {10.1086/153645},
       adsurl = {https://ui.adsabs.harvard.edu/abs/1975ApJ...198..671S}
}

@ARTICLE{bas76,
       author = {{Basko}, M.~M. and {Sunyaev}, R.~A.},
        title = "{The limiting luminosity of accreting neutron stars with magnetic fields.}",
      journal = {\mnras},
         year = 1976,
        month = may,
       volume = {175},
        pages = {395-417},
          doi = {10.1093/mnras/175.2.395},
       adsurl = {https://ui.adsabs.harvard.edu/abs/1976MNRAS.175..395B}
}

@ARTICLE{pott26,
       author = {{Pottschmidt}, Katja and {Kretschmar}, Peter and {Sokolova-Lapa}, Ekaterina and {Ambrosi}, Elena and {Ballhausen}, Ralf and {Becker}, Peter A. and {Berger}, Katrin and {Brumback}, McKinley C. and {Coley}, Joel B. and {Corbet}, Robin H.~D. and {D'A{\`\i}}, Antonino and {DeCesar}, Megan E. and {Ferrigno}, Carlo and {F{\"u}rst}, Felix and {Islam}, Nazma and {Kreykenbohm}, Ingo and {Madurga-Favieres}, Vicente and {Pradhan}, Pragati and {Stierhof}, Jakob and {Thalhammer}, Philipp and {West}, Brent F. and {Wolff}, Michael T. and {Zainab}, Aafia and {Zalot}, Nicolas and {Malacaria}, Christian and {Rothschild}, Richard E. and {Wilms}, J{\"o}rn and {Wood}, Kent S.},
        title = "{Pulse profiles of accreting neutron stars - A review of analysis methods, observations, and theoretical models}",
      journal = {arXiv e-prints},
         year = 2026,
        month = aug,
          eid = {arXiv:2608.20876},
        pages = {arXiv:2608.20876},
          doi = {10.48550/arXiv.2608.20876},
archivePrefix = {arXiv},
       eprint = {2608.20876},
 primaryClass = {astro-ph.HE},
       adsurl = {https://ui.adsabs.harvard.edu/abs/2026arXiv260820876P}
}

@article{Antoniou2019,
  author = {{Antoniou}, V. and {Zezas}, A. and {Drake}, J. J. and et al.},
  title = {The {Chandra} {ACIS} Survey of the Small Magellanic Cloud: Unveiling the Active X-ray Binary Population},
  journal = {ApJ},
  volume = {887},
  pages = {20},
  year = {2019},
  doi = {10.3847/1538-4357/ab4c9c}
}

@article{Coe2015,
  author = {{Coe}, M. J. and {Kirk}, J.},
  title = {SXP 7.92: a new Be/X-ray binary in the Small Magellanic Cloud},
  journal = {MNRAS},
  volume = {452},
  pages = {969},
  year = {2015},
  doi = {10.1093/mnras/stv1326}
}

@article{Corbet1986,
  author = {{Corbet}, R. H. D.},
  title = {The three types of high-mass X-ray pulsator},
  journal = {MNRAS},
  volume = {220},
  pages = {1047},
  year = {1986},
  doi = {10.1093/mnras/220.4.1047}
}

@article{Haberl2016,
  author = {{Haberl}, F. and {Sturm}, R.},
  title = {High-mass X-ray binaries in the Small Magellanic Cloud},
  journal = {A\&A},
  volume = {586},
  pages = {A81},
  year = {2016},
  doi = {10.1051/0004-6361/201527357}
}

@article{Okazaki2001,
  author = {{Okazaki}, A. T. and {Negueruela}, I.},
  title = {A natural explanation for periodic X-ray outbursts in Be/X-ray binaries},
  journal = {A\&A},
  volume = {377},
  pages = {161},
  year = {2001},
  doi = {10.1051/0004-6361:20011098}
}

@ARTICLE{wad13,
       author = {{Wada}, Qazuya and {Tsujimoto}, Masahiro and {Ebisawa}, Ken and {Miller}, Eric D.},
        title = "{Detection of a 522 s Pulsation from the Transient X-Ray Source Suzaku J0102.8-7204 (SXP 523) in the Small Magellanic Cloud}",
      journal = {\pasj},
         year = 2013,
        month = apr,
       volume = {65},
          eid = {L2},
        pages = {L2},
          doi = {10.1093/pasj/65.2.L2},
archivePrefix = {arXiv},
       eprint = {1303.0119},
 primaryClass = {astro-ph.HE},
       adsurl = {https://ui.adsabs.harvard.edu/abs/2013PASJ...65L...2W}
}

@ARTICLE{1996ApJ...465..487V,
       author = {{Verner}, D.~A. and {Ferland}, G.~J. and {Korista}, K.~T. and {Yakovlev}, D.~G.},
        title = "{Atomic Data for Astrophysics. II. New Analytic FITS for Photoionization Cross Sections of Atoms and Ions}",
      journal = {\apj},
         year = 1996,
        month = jul,
       volume = {465},
        pages = {487},
          doi = {10.1086/177435},
archivePrefix = {arXiv},
       eprint = {astro-ph/9601009},
 primaryClass = {astro-ph},
       adsurl = {https://ui.adsabs.harvard.edu/abs/1996ApJ...465..487V}
}

@ARTICLE{2000ApJ...542..914W,
   author = {{Wilms}, J. and {Allen}, A. and {McCray}, R.},
    title = "{On the Absorption of X-Rays in the Interstellar Medium}",
  journal = {\apj},
     year = 2000,
    month = oct,
   volume = 542,
    pages = {914-924},
   adsurl = {http://adsabs.harvard.edu/cgi-bin/nph-bib_query?bibcode=2000ApJ...542..914W&db_key=AST}
}

@ARTICLE{1992ApJ...384..508R,
    author = {{Russell}, S.~C. and {Dopita}, M.~A.},
    title = "Abundances of the heavy elements in the Magellanic Clouds. III - Interpretation of results",
    journal = {\apj},
    year = 1992,
    month = jan,
    volume = 384,
    pages = {508--522},
    url = {http://cdsads.u-strasbg.fr/cgi-bin/nph-bib_query?bibcode=1992ApJ...384..508R&db_key=AST}
}

@article{zhang25,
author = {Zhang, Juan and Chen, Yong and Jia, Shu-Mei and Zhao, Hai-Sheng and Li, Cheng-Kui and Guan, Ju and Zhao, Xiao-Fan and Han, Da-Wei and Cui, Wei-Wei and Xu, Jing-Jing and Wang, Jin and Song, Li-Ming},
doi = {10.1007/s41605-024-00519-z},
issn = {2509-9949},
journal = {Radiat. Detect. Technol. Methods},
title = {{Pile-up fraction on the follow-up X-ray telescope onboard Einstein Probe}},
url = {https://doi.org/10.1007/s41605-024-00519-z},
year = {2025}
}

@ARTICLE{reig11,
       author = {{Reig}, Pablo},
        title = "{Be/X-ray binaries}",
      journal = {\apss},
         year = 2011,
        month = mar,
       volume = {332},
       number = {1},
        pages = {1-29},
          doi = {10.1007/s10509-010-0575-8},
archivePrefix = {arXiv},
       eprint = {1101.5036},
 primaryClass = {astro-ph.HE},
       adsurl = {https://ui.adsabs.harvard.edu/abs/2011Ap&SS.332....1R}
}

@article{yang17,
  author = {Yang, J. and Laycock, S. G. T. and Christodoulou, D. M. and Fingerman, S. and Coe, M. J. and Drake, J. J.},
  title = {A Comprehensive Library of X-Ray Pulsars in the Small Magellanic Cloud: Time Evolution of Their Luminosities and Spin Periods},
  journal = {ApJ},
  volume = {839},
  number = {2},
  pages = {119},
  year = {2017},
  month = {April},
  doi = {10.3847/1538-4357/aa6898},
  url = {https://dx.doi.org/10.3847/1538-4357/aa6898},
  publisher = {American Astronomical Society},
  issn = {0004-637X}
}

@ARTICLE{uda08,
       author = {{Udalski}, A.},
        title = "{XROM and RCOM: Two New OGLE-III Real Time Data Analysis Systems}",
      journal = {\actaa},
         year = 2008,
        month = sep,
       volume = {58},
        pages = {187-192},
          doi = {10.48550/arXiv.0810.2244},
archivePrefix = {arXiv},
       eprint = {0810.2244},
 primaryClass = {astro-ph},
       adsurl = {https://ui.adsabs.harvard.edu/abs/2008AcA....58..187U}
}

@INPROCEEDINGS{xspec,
   author = {{Arnaud}, K.~A.},
    title = "{XSPEC: The First Ten Years}",
booktitle = {Astronomical Data Analysis Software and Systems V},
     year = 1996,
   series = {Astronomical Society of the Pacific Conference Series},
   volume = 101,
   editor = {{Jacoby}, G.~H. and {Barnes}, J.},
    pages = {17},
   adsurl = {http://adsabs.harvard.edu/abs/1996ASPC..101...17A}
}

@ARTICLE{geh86,
       author = {{Gehrels}, N.},
        title = "{Confidence Limits for Small Numbers of Events in Astrophysical Data}",
      journal = {\apj},
         year = 1986,
        month = apr,
       volume = {303},
        pages = {336},
          doi = {10.1086/164079},
       adsurl = {https://ui.adsabs.harvard.edu/abs/1986ApJ...303..336G}
}

@ARTICLE{kri15,
       author = {{Krivonos}, Roman A. and {Tsygankov}, Sergey S. and {Lutovinov}, Alexander A. and {Tomsick}, John A. and {Chakrabarty}, Deepto and {Bachetti}, Matteo and {Boggs}, Steven E. and {Chernyakova}, Masha and {Christensen}, Finn E. and {Craig}, William W. and {F{\"u}rst}, Felix and {Hailey}, Charles J. and {Harrison}, Fiona A. and {Lansbury}, George B. and {Rahoui}, Farid and {Stern}, Daniel and {Zhang}, William W.},
        title = "{NuSTAR Discovery of an Unusually Steady Long-term Spin-up of the Be Binary 2RXP J130159.6-635806}",
      journal = {\apj},
         year = 2015,
        month = aug,
       volume = {809},
       number = {2},
          eid = {140},
        pages = {140},
          doi = {10.1088/0004-637X/809/2/140},
archivePrefix = {arXiv},
       eprint = {1507.04534},
 primaryClass = {astro-ph.HE},
       adsurl = {https://ui.adsabs.harvard.edu/abs/2015ApJ...809..140K}
}

@ARTICLE{chh24,
       author = {{Chhotaray}, Birendra and {Jaisawal}, Gaurava K. and {Nandi}, Prantik and {Naik}, Sachindra and {Kumari}, Neeraj and {Ng}, Mason and {Gendreau}, Keith C.},
        title = "{Long-term Study of the First Galactic Ultraluminous X-Ray Source Swift J0243.6+6124 Using NICER}",
      journal = {\apj},
         year = 2024,
        month = mar,
       volume = {963},
       number = {2},
          eid = {132},
        pages = {132},
          doi = {10.3847/1538-4357/ad235d},
archivePrefix = {arXiv},
       eprint = {2401.15058},
 primaryClass = {astro-ph.HE},
       adsurl = {https://ui.adsabs.harvard.edu/abs/2024ApJ...963..132C}
}

@ARTICLE{fur14,
       author = {{F{\"u}rst}, Felix and {Pottschmidt}, Katja and {Wilms}, J{\"o}rn and {Tomsick}, John A. and {Bachetti}, Matteo and {Boggs}, Steven E. and {Christensen}, Finn E. and {Craig}, William W. and {Grefenstette}, Brian W. and {Hailey}, Charles J. and {Harrison}, Fiona and {Madsen}, Kristin K. and {Miller}, Jon M. and {Stern}, Daniel and {Walton}, Dominic J. and {Zhang}, William},
        title = "{NuSTAR Discovery of a Luminosity Dependent Cyclotron Line Energy in Vela X-1}",
      journal = {\apj},
         year = 2014,
        month = jan,
       volume = {780},
       number = {2},
          eid = {133},
        pages = {133},
          doi = {10.1088/0004-637X/780/2/133},
archivePrefix = {arXiv},
       eprint = {1311.5514},
 primaryClass = {astro-ph.HE},
       adsurl = {https://ui.adsabs.harvard.edu/abs/2014ApJ...780..133F}
}

@ARTICLE{yang26,
       author = {{Yang}, Haonan and {Maitra}, Chandreyee and {Haberl}, Frank and {Kaltenbrunner}, David and {Ducci}, Lorenzo and {Udalski}, Andrzej and {Vasilopoulos}, Georgios},
        title = "{Broad-band study of the Be/X-ray binary pulsar eRASSU J012422.9{\ensuremath{-}}724248 in the Magellanic Bridge, near the eastern wing of the Small Magellanic Cloud}",
      journal = {\mnras},
         year = 2026,
        month = mar,
       volume = {546},
       number = {3},
          eid = {stag144},
        pages = {3},
          doi = {10.1093/mnras/stag144},
archivePrefix = {arXiv},
       eprint = {2601.11120},
 primaryClass = {astro-ph.HE},
       adsurl = {https://ui.adsabs.harvard.edu/abs/2026MNRAS.546ag144Y}
}

@ARTICLE{sem19,
       author = {{Semena}, Andrey N. and {Lutovinov}, Alexander A. and {Mereminskiy}, Ilya A. and {Tsygankov}, Sergey S. and {Shtykovsky}, Andrey E. and {Molkov}, Sergey V. and {Poutanen}, Juri},
        title = "{Observational constraints on the magnetic field of the bright transient Be/X-ray pulsar SXP 4.78}",
      journal = {\mnras},
         year = 2019,
        month = dec,
       volume = {490},
       number = {3},
        pages = {3355-3364},
          doi = {10.1093/mnras/stz2722},
archivePrefix = {arXiv},
       eprint = {1907.06241},
 primaryClass = {astro-ph.HE},
       adsurl = {https://ui.adsabs.harvard.edu/abs/2019MNRAS.490.3355S}
}

@ARTICLE{gra20,
       author = {{Graczyk}, Dariusz and {Pietrzy{\'n}ski}, Grzegorz and {Thompson}, Ian B. and {Gieren}, Wolfgang and {Zgirski}, Bart{\l}omiej and {Villanova}, Sandro and {G{\'o}rski}, Marek and {Wielg{\'o}rski}, Piotr and {Karczmarek}, Paulina and {Narloch}, Weronika and {Pilecki}, Bogumi{\l} and {Taormina}, Monica and {Smolec}, Rados{\l}aw and {Suchomska}, Ksenia and {Gallenne}, Alexandre and {Nardetto}, Nicolas and {Storm}, Jesper and {Kudritzki}, Rolf-Peter and {Ka{\l}uszy{\'n}ski}, Miko{\l}aj and {Pych}, Wojciech},
        title = "{A Distance Determination to the Small Magellanic Cloud with an Accuracy of Better than Two Percent Based on Late-type Eclipsing Binary Stars}",
      journal = {\apj},
         year = 2020,
        month = nov,
       volume = {904},
       number = {1},
          eid = {13},
        pages = {13},
          doi = {10.3847/1538-4357/abbb2b},
archivePrefix = {arXiv},
       eprint = {2010.08754},
 primaryClass = {astro-ph.GA},
       adsurl = {https://ui.adsabs.harvard.edu/abs/2020ApJ...904...13G}
}

@ARTICLE{reig07,
       author = {{Reig}, P. and {Larionov}, V. and {Negueruela}, I. and {Arkharov}, A.~A. and {Kudryavtseva}, N.~A.},
        title = "{The Be/X-ray transient 4U 0115+63/V635 Cassiopeiae. III. Quasi-cyclic variability}",
      journal = {\aap},
         year = 2007,
        month = feb,
       volume = {462},
       number = {3},
        pages = {1081-1089},
          doi = {10.1051/0004-6361:20066217},
archivePrefix = {arXiv},
       eprint = {astro-ph/0611516},
 primaryClass = {astro-ph},
       adsurl = {https://ui.adsabs.harvard.edu/abs/2007A&A...462.1081R}
}

@ARTICLE{kzl09,
       author = {{K{\i}z{\i}lo{\v{g}}lu}, {\"U}. and {{\"O}zbilgen}, S. and {K{\i}z{\i}lo{\v{g}}lu}, N. and {Baykal}, A.},
        title = "{Optical and X-ray outbursts of Be/X-ray binary system SAX J2103.5+4545}",
      journal = {\aap},
         year = 2009,
        month = dec,
       volume = {508},
       number = {2},
        pages = {895-900},
          doi = {10.1051/0004-6361/200912638},
archivePrefix = {arXiv},
       eprint = {0909.1483},
 primaryClass = {astro-ph.HE},
       adsurl = {https://ui.adsabs.harvard.edu/abs/2009A&A...508..895K}
}

@ARTICLE{mon20,
       author = {{Monageng}, I.~M. and {Coe}, M.~J. and {Buckley}, D.~A.~H. and {McBride}, V.~A. and {Kennea}, J.~A. and {Udalski}, A. and {Evans}, P.~A. and {Clark}, J.~S. and {Negueruela}, I.},
        title = "{Optical and X-ray study of the peculiar high-mass X-ray binary XMMU J010331.7-730144}",
      journal = {\mnras},
         year = 2020,
        month = aug,
       volume = {496},
       number = {3},
        pages = {3615-3622},
          doi = {10.1093/mnras/staa1739},
archivePrefix = {arXiv},
       eprint = {2006.07671},
 primaryClass = {astro-ph.SR},
       adsurl = {https://ui.adsabs.harvard.edu/abs/2020MNRAS.496.3615M}
}

@ARTICLE{sch21,
       author = {{Schmidtke}, P.~C. and {Cowley}, A.~P. and {Udalski}, A.},
        title = "{Photometry of Optical Outbursts in the Be/X-Ray Binary Swift J010745.0-722740}",
      journal = {Research Notes of the American Astronomical Society},
         year = 2021,
        month = jun,
       volume = {5},
       number = {6},
          eid = {130},
        pages = {130},
          doi = {10.3847/2515-5172/ac0640},
       adsurl = {https://ui.adsabs.harvard.edu/abs/2021RNAAS...5..130S}
}

@ARTICLE{hin06,
       author = {{Hinkle}, Kenneth H. and {Fekel}, Francis C. and {Joyce}, Richard R. and {Wood}, Peter R. and {Smith}, Verne V. and {Lebzelter}, Thomas},
        title = "{Infrared Spectroscopy of Symbiotic Stars. IV. V2116 Ophiuchi/GX 1+4, The Neutron Star Symbiotic}",
      journal = {\apj},
         year = 2006,
        month = apr,
       volume = {641},
       number = {1},
        pages = {479-487},
          doi = {10.1086/500350},
archivePrefix = {arXiv},
       eprint = {astro-ph/0512253},
 primaryClass = {astro-ph},
       adsurl = {https://ui.adsabs.harvard.edu/abs/2006ApJ...641..479H}
}

@ARTICLE{ser17,
       author = {{Serim}, M.~M. and {{\c{S}}ahiner}, {\c{S}}. and {{\'c}erri-Serim}, D. and {Inam}, S. {\'c}. and {Baykal}, A.},
        title = "{Discovery of a glitch in the accretion-powered pulsar SXP 1062}",
      journal = {\mnras},
         year = 2017,
        month = nov,
       volume = {471},
       number = {4},
        pages = {4982-4989},
          doi = {10.1093/mnras/stx1771},
archivePrefix = {arXiv},
       eprint = {1706.00727},
 primaryClass = {astro-ph.HE},
       adsurl = {https://ui.adsabs.harvard.edu/abs/2017MNRAS.471.4982S}
}

@ARTICLE{laz19,
       author = {{Lazzarini}, M. and {Williams}, B.~F. and {Hornschemeier}, A.~E. and {Antoniou}, V. and {Vasilopoulos}, G. and {Haberl}, F. and {Vulic}, N. and {Yukita}, M. and {Zezas}, A. and {Bodaghee}, A. and {Lehmer}, B.~D. and {Maccarone}, T.~J. and {Ptak}, A. and {Wik}, D. and {Fornasini}, F.~M. and {Hong}, Jaesub and {Kennea}, J.~A. and {Tomsick}, J.~A. and {Venters}, T. and {Udalski}, A. and {Cassity}, A.},
        title = "{Neutron Stars and Black Holes in the Small Magellanic Cloud: The SMC NuSTAR Legacy Survey}",
      journal = {\apj},
         year = 2019,
        month = oct,
       volume = {884},
       number = {1},
          eid = {2},
        pages = {2},
          doi = {10.3847/1538-4357/ab3f32},
archivePrefix = {arXiv},
       eprint = {1909.11110},
 primaryClass = {astro-ph.HE},
       adsurl = {https://ui.adsabs.harvard.edu/abs/2019ApJ...884....2L}
}

@ARTICLE{hab17,
       author = {{Haberl}, F. and {Israel}, G.~L. and {Rodriguez Castillo}, G.~A. and {Vasilopoulos}, G. and {Delvaux}, C. and {De Luca}, A. and {Carpano}, S. and {Esposito}, P. and {Novara}, G. and {Salvaterra}, R. and {Tiengo}, A. and {D'Agostino}, D. and {Udalski}, A.},
        title = "{EXTraS discovery of two pulsators in the direction of the LMC: a Be/X-ray binary pulsar in the LMC and a candidate double-degenerate polar in the foreground}",
      journal = {\aap},
         year = 2017,
        month = feb,
       volume = {598},
          eid = {A69},
        pages = {A69},
          doi = {10.1051/0004-6361/201629744},
archivePrefix = {arXiv},
       eprint = {1610.00904},
 primaryClass = {astro-ph.HE},
       adsurl = {https://ui.adsabs.harvard.edu/abs/2017A&A...598A..69H}
}

@ARTICLE{stu13,
       author = {{Sturm}, R. and {Haberl}, F. and {Freyberg}, M. and {Coe}, M. and {Udalski}, A.},
        title = "{Confirmation of the spin period and coordinates of SXP523 with XMM-Newton}",
      journal = {ATel},
         year = 2013,
        month = jan,
       volume = {4719},
        pages = {1},
       adsurl = {https://ui.adsabs.harvard.edu/abs/2013ATel.4719....1S}
}

@article{GaiaDR3,
    author = {{Gaia Collaboration} and Tanga, P. and Pauwels, T. and David, P. and Mignard, F. and Muinonen, K. and Cellino, A. and Hestroffer, D. and Carry, B. and Dell'Oro, A. and et al.},
    title = {Gaia Data Release 3: The Solar System survey},
    journal = {A\&A},
    volume = {674},
    pages = {A12},
    year = {2023},
    doi = {10.1051/0004-6361/202243796},
    eprint = {2206.05561},
    archivePrefix = {arXiv},
    primaryClass = {astro-ph.EP}
}

@article{buccheri1983search,
  title={Search for pulsed gamma-ray emission from radio pulsars in the COS-B data},
  author={Buccheri, R and Bennett, K and Bignami, GF and Bloemen, JBGM and Boriakoff, V and Caraveo, PA and Hermsen, W and Kanbach, G and Manchester, RN and Masnou, JL and others},
  journal={A\&A},
  volume={128},
  pages={245--251},
  year={1983}
}

@article{schwarzenberg1996fast,
  title={Fast and statistically optimal period search in uneven sampled observations},
  author={Schwarzenberg-Czerny, A},
  journal={ApJL},
  volume={460},
  number={2},
  pages={L107--L110},
  year={1996}
}

@article{lomb1976least,
  title={Least-squares frequency analysis of unequally spaced data},
  author={Lomb, Nicholas R},
  journal={Astrophysics and space science},
  volume={39},
  number={2},
  pages={447--462},
  year={1976},
  publisher={Springer}
}

@article{scargle1982studies,
  title={Studies in astronomical time series analysis. II-Statistical aspects of spectral analysis of unevenly spaced data},
  author={Scargle, Jeffrey D},
  journal={ApJ},
  volume={263},
  pages={835--853},
  year={1982}
}

@article{ferrigno2023energy,
  title={Energy-resolved pulse profiles of accreting pulsars: Diagnostic tools for spectral features},
  author={Ferrigno, Carlo and D’A{\`\i}, Antonino and Ambrosi, Elena},
  journal={A\&A},
  volume={677},
  pages={A103},
  year={2023},
  publisher={EDP Sciences}
}

@article{maniadakis2025spin,
  title={How the spin-phase variability of cyclotron lines shapes the pulsed fraction spectra: Insights from 4U 1538--52},
  author={Maniadakis, Dimitrios K and Sokolova-Lapa, Ekaterina and D’A{\`\i}, Antonino and Ambrosi, Elena and Ferrigno, Carlo and Cusumano, Giancarlo and Anitra, Alessio and Burderi, Luciano and Del Santo, Melania and Di Salvo, Tiziana and others},
  journal={A\&A},
  volume={700},
  pages={A70},
  year={2025},
  publisher={EDP Sciences}
}

@article{tsygankov20074u,
  title={4U 0115+ 63 from RXTE and INTEGRAL data: Pulse profile and cyclotron line energy},
  author={Tsygankov, SS and Lutovinov, AA and Churazov, EM and Sunyaev, RA},
  journal={Astronomy Letters},
  volume={33},
  number={6},
  pages={368--384},
  year={2007},
  publisher={Springer}
}

@article{wang2022timing,
  title={Timing properties of the X-ray accreting pulsar 1A 0535+ 262 studied with Insight-HXMT},
  author={Wang, PJ and Kong, LD and Zhang, S and Doroshenko, V and Santangelo, A and Ji, L and Yorgancioglu, ES and Chen, YP and Zhang, SN and Qu, JL and others},
  journal={ApJ},
  volume={935},
  number={2},
  pages={125},
  year={2022},
  publisher={The American Astronomical Society}
}

@article{nakajima2006further,
  title={A further study of the luminosity-dependent cyclotron resonance energies of the binary X-ray pulsar 4U 0115+ 63 with the Rossi X-ray timing explorer},
  author={Nakajima, Motoki and Mihara, Tatehiro and Makishima, Kazuo and Niko, Hisako},
  journal={ApJ},
  volume={646},
  number={2},
  pages={1125--1138},
  year={2006}
}

@article{roy2024luminosity,
  title={Luminosity dependence of the multiple cyclotron lines in 4U 0115+ 63},
  author={Roy, Kinjal and Manikantan, Hemanth and Paul, Biswajit},
  journal={A\&A},
  volume={690},
  pages={A50},
  year={2024},
  publisher={EDP Sciences}
}

@article{ambrosi2026elusive,
  title={The elusive cyclotron line in 4U 1901+ 03: Hidden, yet present},
  author={Ambrosi, Elena and D’A{\'\i}, Antonino and Cusumano, Giancarlo and Ferrigno, Carlo and Sokolova-Lapa, Ekaterina and Maniadakis, Dimitrios K and Tutone, Antonio and Vasilopoulos, Georgios and Kretschmar, Peter and Malacaria, Christian and others},
  journal={A\&A},
  volume={709},
  pages={A42},
  year={2026},
  publisher={EDP Sciences}
}

@article{gaudin2024discovery,
  title={Discovery of a Rare Eclipsing Be/X-Ray Binary System, Swift J010902. 6-723710= SXP 182},
  author={Gaudin, Thomas M and Kennea, Jamie A and Coe, Malcolm J and Monageng, Itumeleng M and Udalski, Andrzej and Townsend, Lee J and Buckley, David AH and Evans, Phil A},
  journal={ApJL},
  volume={965},
  number={1},
  pages={L10},
  year={2024},
  publisher={The American Astronomical Society}
}

@article{dickey1990hi,
  title={HI in the galaxy.},
  author={Dickey, John M and Lockman, Felix J},
  journal={Annual review of astronomy and astrophysics},
  volume={28},
  pages={215--261},
  year={1990}
}

@article{staubert2019cyclotron,
  title={Cyclotron lines in highly magnetized neutron stars},
  author={Staubert, R and Tr{\"u}mper, J and Kendziorra, E and Klochkov, D and Postnov, K and Kretschmar, P and Pottschmidt, Katja and Haberl, F and Rothschild, RE and Santangelo, A and others},
  journal={A\&A},
  volume={622},
  pages={A61},
  year={2019},
  publisher={EDP Sciences}
}

@article{rajoelimanana2011very,
  title={Very long-term optical variability of high-mass X-ray binaries in the Small Magellanic Cloud},
  author={Rajoelimanana, AF and Charles, PA and Udalski, A},
  journal={MNRAS},
  volume={413},
  number={3},
  pages={1600--1622},
  year={2011},
  publisher={Blackwell Publishing Ltd Oxford, UK}
}

@article{huang2025orbital,
  title={Orbital phase shifts of Type-I outbursts in EXO 2030+ 375},
  author={Huang, Run-Ting and Ji, Long and Yan, Jing-Zhi},
  journal={ApJ},
  volume={984},
  number={1},
  pages={66},
  year={2025},
  publisher={The American Astronomical Society}
}

@article{martin2024disc,
  title={Disc precession in Be/X-ray binaries drives superorbital variations of outbursts and colour},
  author={Martin, Rebecca G and Charles, Philip A},
  journal={MNRAS: Letters},
  volume={528},
  number={1},
  pages={L59--L65},
  year={2024},
  publisher={Oxford University Press}
}

@article{suffak2025investigating,
  title={Investigating Kozai--Lidov oscillations and disc tearing in Be star discs},
  author={Suffak, MW and Jones, CE and Carciofi, Alex Cavali{\'e}ri},
  journal={MNRAS},
  volume={536},
  number={3},
  pages={2234--2259},
  year={2025},
  publisher={Oxford University Press}
}

@article{vasilopoulos2016multi,
  title={Multi-wavelength properties of IGR J05007- 7047 (LXP 38.55) and identification as a Be X-ray binary pulsar in the LMC},
  author={Vasilopoulos, G and Haberl, F and Delvaux, C and Sturm, R and Udalski, A},
  journal={MNRAS},
  volume={461},
  number={2},
  pages={1875--1884},
  year={2016},
  publisher={Oxford University Press}
}

@article{okazaki2002viscous,
  title={Viscous effects on the interaction between the coplanar decretion disc and the neutron star in Be/X-ray binaries},
  author={Okazaki, AT and Bate, MR and Ogilvie, GI and Pringle, JE},
  journal={MNRAS},
  volume={337},
  number={3},
  pages={967--980},
  year={2002},
  publisher={Blackwell Science Ltd Oxford, UK}
}

@article{martin2014giant,
  title={Giant outbursts in Be/X-ray binaries},
  author={Martin, Rebecca G and Nixon, Chris and Armitage, Philip J and Lubow, Stephen H and Price, Daniel J},
  journal={ApJL},
  volume={790},
  number={2},
  pages={L34},
  year={2014},
  publisher={The American Astronomical Society}
}

@article{panoglou2016discs,
  title={Be discs in binary systems--I. Coplanar orbits},
  author={Panoglou, Despina and Carciofi, Alex C and Vieira, Rodrigo G and Cyr, Isabelle H and Jones, Carol E and Okazaki, Atsuo T and Rivinius, Thomas},
  journal={MNRAS},
  volume={461},
  number={3},
  pages={2616--2629},
  year={2016},
  publisher={Oxford University Press}
}

@article{rajoelimanana2016orbital,
  title={Orbital and superorbital monitoring of the Be/X-ray binary A0538--66: constraints on the system parameters},
  author={Rajoelimanana, AF and Charles, PA and Meintjes, PJ and Townsend, LJ and Schurch, MPE and Udalski, A},
  journal={MNRAS},
  volume={464},
  number={4},
  pages={4133--4144},
  year={2016},
  publisher={The Royal Astronomical Society}
}

@article{lee1991viscous,
  title={Viscous excretion discs around Be stars},
  author={Lee, Umin and Saio, Hideyuki and Osaki, Yoji},
  journal={MNRAS},
  volume={250},
  number={2},
  pages={432--437},
  year={1991},
  publisher={The Royal Astronomical Society}
}

@article{townsend2020orbital,
  title={Orbital and superorbital periods in ULX pulsars, disc-fed HMXBs, Be/X-ray binaries, and double-periodic variables},
  author={Townsend, LJ and Charles, PA},
  journal={MNRAS: Letters},
  volume={495},
  number={1},
  pages={L139--L143},
  year={2020},
  publisher={Oxford University Press}
}

@article{mcgowan2008optical,
  title={Optical and X-ray variability of two Small Magellanic Cloud X-ray binary pulsars--SXP46. 6 and SXP6. 85},
  author={McGowan, KE and Coe, MJ and Schurch, MPE and Corbet, RHD and Galache, JL and Udalski, A},
  journal={MNRAS},
  volume={384},
  number={2},
  pages={821--826},
  year={2008},
  publisher={Blackwell Publishing Ltd Oxford, UK}
}

@article{mcgowan2003stability,
  title={On the stability of the 421-d periodicity in A0538-66},
  author={McGowan, Katherine E and Charles, Phil A},
  journal={MNRAS},
  volume={339},
  number={3},
  pages={748--756},
  year={2003},
  publisher={Blackwell Science Ltd Oxford, UK}
}

@article{martin2011tidal,
  title={Tidal warping and precession of Be star decretion discs},
  author={Martin, Rebecca G and Pringle, JE and Tout, Christopher A and Lubow, Stephen H},
  journal={MNRAS},
  volume={416},
  number={4},
  pages={2827--2839},
  year={2011},
  publisher={Blackwell Publishing Ltd Oxford, UK}
}

@article{bird2012periodicities,
  title={On the periodicities present in the optical light curves of Small Magellanic Cloud Be/X-ray binaries},
  author={Bird, AJ and Coe, MJ and McBride, VA and Udalski, A},
  journal={MNRAS},
  volume={423},
  number={4},
  pages={3663--3678},
  year={2012},
  publisher={Blackwell Publishing Ltd Oxford, UK}
}

@article{moritani2013precessing,
  title={Precessing warped be disk triggering the giant outbursts in 2009 and 2011 in a 0535+ 262/v725 tau},
  author={Moritani, Yuki and Nogami, Daisaku and Okazaki, Atsuo T and Imada, Akira and Kambe, Eiji and Honda, Satoshi and Hashimoto, Osamu and Mizoguchi, Sahori and Kanda, Yuichi and Sadakane, Kozo and others},
  journal={PASJ},
  volume={65},
  number={4},
  pages={83},
  year={2013},
  publisher={Oxford University Press Oxford, UK}
}

@ARTICLE{lut09,
       author = {{Lutovinov}, A.~A. and {Tsygankov}, S.~S.},
        title = "{Timing characteristics of the hard X-ray emission from bright X-ray pulsars based on INTEGRAL data}",
      journal = {Astronomy Letters},
         year = 2009,
        month = jul,
       volume = {35},
       number = {7},
        pages = {433-456},
          doi = {10.1134/S1063773709070019},
archivePrefix = {arXiv},
       eprint = {0907.4288},
 primaryClass = {astro-ph.HE},
       adsurl = {https://ui.adsabs.harvard.edu/abs/2009AstL...35..433L}
}

@article{bec12,
  author = {Becker, P. A. and Klochkov, D. and Schönherr, G. and Nishimura, O. and Ferrigno, C. and Caballero, I. and Kretschmar, P. and Wolff, M. T. and Wilms, J. and Staubert, R.},
  title = {Spectral formation in accreting X-ray pulsars: bimodal variation of the cyclotron energy with luminosity},
  journal = {A\&A},
  year = {2012},
  volume = {544},
  pages = {A47},
  doi = {10.1051/0004-6361/201219065},
  eprint = {1205.5316},
  archivePrefix = {arXiv},
  primaryClass = {astro-ph.HE}
}

@ARTICLE{hab00,
       author = {{Haberl}, F. and {Sasaki}, M.},
        title = "{Doubling the number of Be/X-ray binaries in the SMC}",
      journal = {\aap},
         year = 2000,
        month = jul,
       volume = {359},
        pages = {573-585},
          doi = {10.48550/arXiv.astro-ph/0005226},
archivePrefix = {arXiv},
       eprint = {astro-ph/0005226},
 primaryClass = {astro-ph},
       adsurl = {https://ui.adsabs.harvard.edu/abs/2000A&A...359..573H}
}

@ARTICLE{liu24,
       author = {{Liu}, Boyuan and {Sartorio}, Nina S. and {Izzard}, Robert G. and {Fialkov}, Anastasia},
        title = "{Population synthesis of Be X-ray binaries: metallicity dependence of total X-ray outputs}",
      journal = {\mnras},
         year = 2024,
        month = jan,
       volume = {527},
       number = {3},
        pages = {5023-5048},
          doi = {10.1093/mnras/stad3475},
archivePrefix = {arXiv},
       eprint = {2308.06154},
 primaryClass = {astro-ph.HE},
       adsurl = {https://ui.adsabs.harvard.edu/abs/2024MNRAS.527.5023L}
}

@ARTICLE{rag05,
       author = {{Raguzova}, N.~V. and {Popov}, S.~B.},
        title = "{Be X-ray binaries and candidates}",
      journal = {Astronomical and Astrophysical Transactions},
         year = 2005,
        month = jun,
       volume = {24},
       number = {3},
        pages = {151-185},
          doi = {10.1080/10556790500497311},
archivePrefix = {arXiv},
       eprint = {astro-ph/0505275},
 primaryClass = {astro-ph},
       adsurl = {https://ui.adsabs.harvard.edu/abs/2005A&AT...24..151R}
}

@ARTICLE{for23,
       author = {{Fortin}, Francis and {Garc{\'\i}a}, Federico and {Simaz Bunzel}, Adolfo and {Chaty}, Sylvain},
        title = "{A catalogue of high-mass X-ray binaries in the Galaxy: from the INTEGRAL to the Gaia era}",
      journal = {\aap},
         year = 2023,
        month = mar,
       volume = {671},
          eid = {A149},
        pages = {A149},
          doi = {10.1051/0004-6361/202245236},
archivePrefix = {arXiv},
       eprint = {2302.02656},
 primaryClass = {astro-ph.HE},
       adsurl = {https://ui.adsabs.harvard.edu/abs/2023A&A...671A.149F}
}

@ARTICLE{web72,
       author = {{Webster}, B. Louise and {Martin}, W. L. and {Feast}, M. W. and {Andrews}, P. J.},
        title = "{Optical Candidate for SMC X-1}",
      journal = {Nature Physical Science},
         year = 1972,
        month = dec,
       volume = {240},
        pages = {183},
          doi = {10.1038/physci240183b0},
       adsurl = {https://ui.adsabs.harvard.edu/abs/1972NPhS..240..183W}
}

@ARTICLE{vink01,
       author = {{Vink}, J. S. and {de Koter}, A. and {Lamers}, H. J. G. L.~M.},
        title = "{Mass-loss predictions for O and B stars as a function of metallicity}",
      journal = {\aap},
         year = 2001,
        month = apr,
       volume = {369},
        pages = {574-588},
          doi = {10.1051/0004-6361:20010127},
       adsurl = {https://ui.adsabs.harvard.edu/abs/2001A&A...369..574V}
}

@ARTICLE{anto10,
       author = {{Antoniou}, V. and {Zezas}, A. and {Hatzidimitriou}, D. and {Kalogera}, V.},
        title = "{Star Formation History and X-ray Binary Populations: The Case of the Small Magellanic Cloud}",
      journal = {\apj},
         year = 2010,
        month = jun,
       volume = {716},
       number = {2},
        pages = {L140-L145},
          doi = {10.1088/2041-8205/716/2/L140},
       adsurl = {https://ui.adsabs.harvard.edu/abs/2010ApJ...716L.140A}
}

@ARTICLE{anto16,
       author = {{Antoniou}, V. and {Zezas}, A.},
        title = "{Star formation history and X-ray binary populations in the Small Magellanic Cloud}",
      journal = {\mnras},
         year = 2016,
        month = jun,
       volume = {459},
       number = {1},
        pages = {528-545},
          doi = {10.1093/mnras/stw649},
       adsurl = {https://ui.adsabs.harvard.edu/abs/2016MNRAS.459..528A}
}

@ARTICLE{klus14,
       author = {{Klus}, H. and {Ho}, W.~C.~G. and {Coe}, M.~J. and {Corbet}, R.~H.~D. and {Townsend}, L.~J.},
        title = "{Spin period change and the magnetic fields of neutron stars in Be X-ray binaries in the Small Magellanic Cloud}",
      journal = {\mnras},
         year = 2014,
        month = feb,
       volume = {437},
       number = {4},
        pages = {3863-3882},
          doi = {10.1093/mnras/stt2192},
archivePrefix = {arXiv},
       eprint = {1311.4343},
 primaryClass = {astro-ph.SR},
       adsurl = {https://ui.adsabs.harvard.edu/abs/2014MNRAS.437.3863K}
}

@ARTICLE{wada12,
       author = {{Wada}, Q. and {Tsujimoto}, M. and {Ebisawa}, K.},
        title = "{Discovery of a new X-ray Transient Pulsar Suzaku J0102-7204 in the SMC}",
      journal = {ATel},
         year = 2012,
        month = dec,
       volume = {4628},
        pages = {1},
       adsurl = {https://ui.adsabs.harvard.edu/abs/2012ATel.4628....1W}
}

@ARTICLE{stu11,
       author = {{Sturm}, R. and {Haberl}, F. and {Pietsch}, W. and {Udalski}, A.},
        title = "{2XMM J010247.4-720449 is a Be/X-ray binary, detected in outburst with Swift}",
      journal = {ATel},
         year = 2011,
        month = nov,
       volume = {3761},
        pages = {1},
       adsurl = {https://ui.adsabs.harvard.edu/abs/2011ATel.3761....1S}
}

@ARTICLE{kni11,
       author = {{Knigge}, Christian and {Coe}, Malcolm J. and {Podsiadlowski}, Philipp},
        title = "{Two populations of X-ray pulsars produced by two types of supernova}",
      journal = {\nat},
         year = 2011,
        month = nov,
       volume = {479},
       number = {7373},
        pages = {372-375},
          doi = {10.1038/nature10529},
archivePrefix = {arXiv},
       eprint = {1111.2051},
 primaryClass = {astro-ph.SR},
       adsurl = {https://ui.adsabs.harvard.edu/abs/2011Natur.479..372K}
}

@ARTICLE{cheng14,
       author = {{Cheng}, Z.-Q. and {Shao}, Y. and {Li}, X.-D.},
        title = "{On the Spin Period Distribution in Be/X-Ray Binaries}",
      journal = {\apj},
         year = 2014,
        month = may,
       volume = {786},
       number = {2},
          eid = {128},
        pages = {128},
          doi = {10.1088/0004-637X/786/2/128},
       adsurl = {https://ui.adsabs.harvard.edu/abs/2014ApJ...786..128C}
}

@ARTICLE{xu19,
       author = {{Xu}, Xiao-Tian and {Li}, Xiang-Dong},
        title = "{On the Bimodal Spin-period Distribution of Be/X-Ray Pulsars}",
      journal = {\apj},
         year = 2019,
        month = feb,
       volume = {872},
       number = {1},
          eid = {102},
        pages = {102},
          doi = {10.3847/1538-4357/aafee0},
archivePrefix = {arXiv},
       eprint = {1901.04707},
 primaryClass = {astro-ph.HE},
       adsurl = {https://ui.adsabs.harvard.edu/abs/2019ApJ...872..102X}
}

@article{schmidtke2012probable,
  title={The Probable Orbital Period of SXP1062 (CXO J012745. 97-733256.5)},
  author={Schmidtke, PC and Cowley, AP and Udalski, A},
  journal={ATel},
  volume={4596},
  pages={1},
  year={2012}
}

@article{vasilopoulos2017detection,
  title={Detection of a new X-ray outburst from the SMC Be/X-ray binary Swift J010745. 0-722740, confirming the 1180 d orbital period},
  author={Vasilopoulos, G and Haberl, F and Maggi, P},
  journal={ATel},
  volume={10253},
  pages={1},
  year={2017}
}

@article{maggi2014swift,
  title={Swift J010745. 0-722740, a new SMC Be/X-ray binary with possibly a very long orbital period},
  author={Maggi, P and Sturm, R and Haberl, F and Vasilopoulos, G and Udalski, A},
  journal={ATel},
  volume={5778},
  pages={1},
  year={2014}
}

@article{Jaisawal2023,
  author = {Jaisawal, G. K. and Vasilopoulos, G. and Naik, S. and Maitra, C. and Malacaria, C. and Chhotaray, B. and Gendreau, K. C. and Guillot, S. and Ng, M. and Sanna, A.},
  title = {On the cyclotron absorption line and evidence of the spectral transition in SMC X-2 during 2022 giant outburst},
  journal = {MNRAS},
  volume = {521},
  number = {3},
  pages = {3951-3961},
  year = {2023},
  doi = {10.1093/mnras/stad781},
  url = {https://doi.org/10.1093/mnras/stad781}
}

@article{Maitra2018,
  author = {Maitra, C. and Paul, B. and Haberl, F. and Vasilopoulos, G.},
  title = {Detection of a cyclotron line in SXP 15.3 during its 2017 outburst},
  journal = {MNRAS: Letters},
  volume = {480},
  number = {1},
  pages = {L136-L140},
  year = {2018},
  doi = {10.1093/mnrasl/sly141},
  url = {https://doi.org/10.1093/mnrasl/sly141}
}

@ARTICLE{reig26,
       author = {{Reig}, Pablo},
        title = "{Be/X-Ray Binaries: Phenomenology, Variability, and Accretion Dynamics}",
      journal = {Universe},
         year = 2026,
        month = jul,
       volume = {12},
       number = {7},
          eid = {201},
        pages = {201},
          doi = {10.3390/universe12070201},
archivePrefix = {arXiv},
       eprint = {2607.18980},
 primaryClass = {astro-ph.HE},
       adsurl = {https://ui.adsabs.harvard.edu/abs/2026Univ...12..201R}
}

@ARTICLE{cas14,
       author = {{Casares}, J. and {Negueruela}, I. and {Rib{\'o}}, M. and {Ribas}, I. and {Paredes}, J.~M. and {Herrero}, A. and {Sim{\'o}n-D{\'\i}az}, S.},
        title = "{A Be-type star with a black-hole companion}",
      journal = {\nat},
         year = 2014,
        month = jan,
       volume = {505},
       number = {7483},
        pages = {378-381},
          doi = {10.1038/nature12916},
archivePrefix = {arXiv},
       eprint = {1401.3711},
 primaryClass = {astro-ph.SR},
       adsurl = {https://ui.adsabs.harvard.edu/abs/2014Natur.505..378C}
}

@ARTICLE{jan23,
       author = {{Janssens}, S. and {Shenar}, T. and {Degenaar}, N. and {Bodensteiner}, J. and {Sana}, H. and {Audenaert}, J. and {Frost}, A.~J.},
        title = "{MWC 656 is unlikely to contain a black hole}",
      journal = {\aap},
         year = 2023,
        month = sep,
       volume = {677},
          eid = {L9},
        pages = {L9},
          doi = {10.1051/0004-6361/202347318},
archivePrefix = {arXiv},
       eprint = {2308.08642},
 primaryClass = {astro-ph.SR},
       adsurl = {https://ui.adsabs.harvard.edu/abs/2023A&A...677L...9J}
}

@ARTICLE{pf02,
       author = {{Pfahl}, Eric and {Rappaport}, Saul and {Podsiadlowski}, Philipp and {Spruit}, Hendrik},
        title = "{A New Class of High-Mass X-Ray Binaries: Implications for Core Collapse and Neutron Star Recoil}",
      journal = {\apj},
         year = 2002,
        month = jul,
       volume = {574},
       number = {1},
        pages = {364-376},
          doi = {10.1086/340794},
archivePrefix = {arXiv},
       eprint = {astro-ph/0109521},
 primaryClass = {astro-ph},
       adsurl = {https://ui.adsabs.harvard.edu/abs/2002ApJ...574..364P}
}

@article{mus22,
  author  = {Mushtukov, A. A. and Tsygankov, S. S.},
  title   = {Accreting strongly magnetised neutron stars: X-ray pulsars},
  journal = {A\&AR},
  volume  = {30},
  number  = {1},
  pages   = {1},
  year    = {2022},
  doi     = {10.1007/s00159-022-00140-0},
  eprint  = {2204.14185},
  archivePrefix = {arXiv},
  primaryClass = {astro-ph.HE}
}

@article{buchner2014x,
  title={X-ray spectral modelling of the AGN obscuring region in the CDFS: Bayesian model selection and catalogue},
  author={Buchner, J and Georgakakis, A and Nandra, K and Hsu, L and Rangel, C and Brightman, M and Merloni, A and Salvato, M and Donley, J and Kocevski, D},
  journal={A\&A},
  volume={564},
  pages={A125},
  year={2014},
  publisher={EDP Sciences}
}

@article{treiber2025two,
  title={Two decades of optical variability of Small Magellanic Cloud high-mass X-ray binaries},
  author={Treiber, Helena and Vasilopoulos, Georgios and Bailyn, CD and Haberl, Frank and Udalski, Andrzej},
  journal={A\&A},
  volume={694},
  pages={A43},
  year={2025},
  publisher={EDP Sciences}
}

@article{townsend2011ontheorbital,
  title={On the orbital parameters of Be/X-ray binaries in the Small Magellanic Cloud},
  author={Townsend, LJ and Coe, MJ and Corbet, RHD and Hill, AB},
  journal={MNRAS},
  volume={416},
  number={2},
  pages={1556--1565},
  year={2011},
  publisher={The Royal Astronomical Society}
}

@article{townsend2011theorbital,
  title={The orbital solution and spectral classification of the high-mass X-ray binary IGR J01054- 7253 in the Small Magellanic Cloud},
  author={Townsend, LJ and Coe, MJ and Corbet, RHD and McBride, VA and Hill, AB and Bird, AJ and Schurch, MPE and Haberl, F and Sturm, R and Pathak, D and others},
  journal={MNRAS},
  volume={410},
  number={3},
  pages={1813--1824},
  year={2011},
  publisher={Blackwell Publishing Ltd Oxford, UK}
}

@article{beri2021evolution,
  title={Evolution of timing and spectral characteristics of 4U 1901+ 03 during its 2019 outburst using the Swift and NuSTAR observatories},
  author={Beri, Aru and Girdhar, Tinku and Iyer, Nirmal K and Maitra, Chandreyee},
  journal={MNRAS},
  volume={500},
  number={1},
  pages={1350--1365},
  year={2021},
  publisher={Oxford University Press}
}

\bsp	
\label{lastpage}
\end{document}